\documentclass[aps,prab,reprint,superscriptaddress,longbibliography]{revtex4-2}
\usepackage{amsmath}
\usepackage{dcolumn}
\usepackage{graphicx}
\begin{document}

\title{Thresholds of longitudinal coupled-bunch instabilities in double-harmonic rf systems}

\author{R. Heine}
\email[Contact author: ]{ruben.nicholas.heine@cern.ch}
\affiliation{Technische Universit\"at Berlin, Berlin, Germany}
\affiliation{CERN, Geneva, Switzerland}

\author{I. Karpov}
\affiliation{CERN, Geneva, Switzerland}

\author{W. Keusgen}
\affiliation{Technische Universit\"at Berlin, Berlin, Germany}

\date{December 25, 2026}

\begin{abstract}
Longitudinal coupled-bunch instabilities (CBI) limit the achievable beam intensity in many synchrotrons.
Double-harmonic rf (DHRF) systems stabilize the beam by increasing the synchrotron frequency spread, but they can also degrade stability.
To gain a broader understanding of CBI and to identify rf settings that allow higher beam intensities, we study their thresholds in single-harmonic rf (SHRF) and DHRF systems with the Lebedev equation and the stability diagram (SD) method.
For this purpose, we re-derive the threshold condition for an arbitrary narrowband impedance and introduce a finite growth rate, which regularizes otherwise diverging SDs.
With analytical approximations, we show that, for short bunches, the ratio of DHRF and SHRF thresholds moves between two limits depending on the growth rate.
Furthermore, a parameter scan including more than 100\,000 SDs reveals general regimes in which DHRF systems improve or degrade the beam stability.
These regimes are largely determined by the derivative of the synchrotron frequency with respect to the oscillation energy at the amplitude where the instability occurs, rather than by the overall spread.
We validate the SD method and our findings with macroparticle simulations, which confirm the predicted relation between intensity and growth rate for a broad range of beam and rf parameters.
Finally, beam measurements at the CERN Super Proton Synchrotron for different rf settings and bunch lengths agree well with the predictions, revealing both improved and degraded stability.
\end{abstract}

\maketitle

\section{Introduction}

Higher beam intensities extend the physics reach of colliders and fixed-target experiments by increasing the luminosity and the event rates, respectively.
Upgrade programs therefore continue to raise the intensity of synchrotrons, and longitudinal coupled-bunch instabilities (CBI) are among the effects that limit this push~\cite{Amman1969,Barton1971,Boussard1971,Sugiyama2017,Bhat2021,Shaposhnikova2016}.
They are caused by long-range wakefields of narrowband impedance sources, such as higher-order modes (HOMs) of rf cavities, which couple the longitudinal motion of successive bunches (see, e.g., Ref.~\cite{Chao}).
Above an intensity threshold, this coupling drives unstable coherent oscillations, which degrade the beam quality and, in the worst case, lead to beam loss.
A common mitigation is a higher-harmonic rf system, which operates at an integer multiple of the main rf frequency.
It increases the synchrotron frequency spread within the bunch and thereby strengthens Landau damping~\cite{Balbekov1987,Bohl1998,Shaposhnikova2005,Bhat,Brennan2004}; such systems are also common in electron storage rings~\cite{Penco2006}.

Together, the main and higher-harmonic rf systems form a double-harmonic rf (DHRF) system.
It mostly operates either in the bunch-shortening mode (BSM), with both rf systems in phase, or in the bunch-lengthening mode (BLM), with the two in counterphase.
Both modes have been applied to stabilize high-intensity proton beams, for example, BSM at the CERN Super Proton Synchrotron (SPS) with a fourth-harmonic rf system~\cite{Bohl1998,Shaposhnikova2005}, and BLM at the CERN Proton Synchrotron Booster (PSB)~\cite{Albright2022}.
BLM in addition reduces the peak line density and mitigates space charge in the PSB~\cite{Albright2021}, as well as in rapid-cycling synchrotrons such as the J-PARC RCS and ISIS~\cite{Tamura2009,Seville2007}.
However, a larger synchrotron frequency spread does not necessarily raise the CBI threshold: in the CERN SPS, BLM has been observed to degrade the stability, even compared with a single-harmonic rf (SHRF) system~\cite{Bohl1998,Shaposhnikova2005}.

To explain such observations and to guide the choice of rf settings that maximize the CBI threshold for given beam parameters, a precise calculation of the threshold in SHRF and DHRF systems is required.
Several approaches exist, based on different formulations of the linearized Vlasov equation, such as Sacherer's integral equation~\cite{Sacherer} or the Lebedev equation~\cite{Lebedev2}.
For a single narrowband impedance, Balbekov and Ivanov solved the Lebedev equation with the stability diagram (SD) method, which visualizes the nature of the beam response and determines the intensity threshold in the limit of a vanishing growth rate, i.e., the marginal threshold~\cite{Ivanov}.
The marginal threshold also allows analytical approximations of the Lebedev solution: for short bunches, they have been derived with the small-angle approximation (SAA) for SHRF~\cite{Ivanov,IvanFCC,Karpov2024} and for DHRF in BSM and BLM~\cite{Balbekov1987,Mauro}.
For longer bunches, especially in DHRF systems, where the higher-harmonic voltage restricts the SAA to even shorter bunches, the threshold has to be evaluated numerically for the actual rf potential, including the full nonlinearity of the synchrotron motion.
Such evaluations have mostly been performed for specific cases, with a given synchrotron, beam, and impedance.
So far, the CBI threshold in DHRF systems and its dependence on the beam and rf parameters have not been analyzed systematically.
The same holds for finite growth rates, whose effect on the threshold is known analytically only for short bunches in SHRF~\cite{Elena}.

\newpage
In this paper, we study CBI thresholds over a broad range of beam and rf parameters with the Lebedev equation and the SD method to understand in more depth when and why a DHRF system improves or degrades the stability.
First, we re-derive the threshold condition of Ref.~\cite{Ivanov} for an arbitrary narrowband impedance.
We then introduce a finite growth rate into the SD method.
This regularizes the SDs where they would otherwise diverge, such as for a synchrotron frequency that is non-monotonic in the oscillation energy or a particle distribution whose derivative with respect to this energy is singular.
For short bunches, we derive a scaling factor between the DHRF and SHRF thresholds that holds for growth rates large compared with the synchrotron frequency spread.
At small growth rates, the ratio instead approaches the known scaling factor of the marginal threshold.
For longer bunches, we evaluate more than 100\,000 SDs numerically, varying the bunch length, the voltage ratio, the harmonic ratio, the relative phase of the two rf systems, the tail form factor of the particle distribution, and the resonant frequency of the driving impedance.
From this scan, we identify regimes in which a DHRF system improves or degrades the stability for a given growth rate.
We show that these regimes are largely determined by the derivative of the synchrotron frequency with respect to the oscillation energy at the amplitude where the instability occurs, rather than by the overall spread.
Furthermore, we disentangle the influences of the different parameters on the location of the instability and on the threshold itself.
Finally, we compare the predictions with macroparticle simulations and beam measurements.
Simulations with BLonD~\cite{Blond} confirm that the SD method predicts the relation between intensity and growth rate with very high accuracy over a broad range of beam and rf parameters, even for complex cases with a non-monotonic amplitude dependence of the synchrotron frequency.
In measurements at the CERN SPS, we study instabilities driven by an HOM at 914~MHz in BSM and BLM.
The observed stability and growth rates agree well with the predictions, including the loss of stability for long bunches in BLM.

The paper is organized as follows.
Section~\ref{sec:dynamics} summarizes the theory, from the Lebedev equation to the SD method and the SAA.
In Section~\ref{sec:threshold}, we introduce the threshold condition for an arbitrary impedance and the scaled model adopted throughout.
The finite growth rate and the short-bunch limits follow in Section~\ref{sec:growth}.
Section~\ref{sec:scan} presents the threshold maps and the stability regimes.
We compare the results with macroparticle simulations in Section~\ref{sec:sim} and with measurements at the CERN SPS in Section~\ref{sec:meas}.
Section~\ref{sec:conclusions} concludes.
\section{Longitudinal Beam Dynamics and Stability in Synchrotrons}
\label{sec:dynamics}

The stability of a bunched beam is commonly evaluated in two steps~\cite{Chao}: first, the stationary state is determined for a given rf system and particle distribution; second, small perturbations of this state are examined with the linearized Vlasov equation.

Following this approach, we introduce the stationary quantities, then revisit the perturbation formalism leading to the Lebedev equation, and reduce it for a single narrowband impedance to a scalar threshold condition.
This condition is then solved with the SD method and, for short bunches, analytically.

\subsection{Synchrotron motion}
For this analysis, we assume a uniformly filled ring with $M$ identical bunches, each of $N_p$ particles with charge $q$.
The motion of a particle is described relative to the synchronous particle with the energy $E_0$ and the rf phase $\phi_{s0}$ by its energy deviation $\Delta E$ and its rf phase deviation $\phi$.
In the conjugate coordinates $[\phi, \Delta E/(h\omega_0)]$, the classical equations of motion read~\cite{Lee2019, Chao}
\begin{align}
    \frac{d\phi}{dt} &= \frac{h^2\omega_0^2\eta}{\beta^2 E_0}\,\left(\frac{\Delta E}{h\omega_0}\right), \label{eq:eom_phi}\\
    \frac{d}{dt}\left(\frac{\Delta E}{h\omega_0}\right) &= \frac{q}{2\pi h}\left[V_t(\phi) - V_t(0)\right], \label{eq:eom_dE}
\end{align}
where $\omega_0 = 2\pi f_0$ is the angular revolution frequency, $h$ the harmonic number, $\eta$ the slip factor, and $\beta = v/c$ the relativistic velocity factor.
The total voltage $V_t$ is in general the sum of the rf voltage and the stationary beam-induced voltage.
The narrowband impedances considered in this work are located away from the harmonics of the bunch spacing frequency $M f_0$ and are therefore not excited by the stationary beam.
Consequently, we neglect potential-well distortion for the stationary case and set $V_t = V_\mathrm{rf}$.
The voltage in a DHRF system is written as
\begin{equation}
    V_\mathrm{rf}(\phi) = V_0\left[\sin(\phi + \phi_{s0}) + r_v \sin(r_h\phi + r_h\phi_{s0} + \Phi_2)\right],
    \label{eq:vrf}
\end{equation}
with $V_0$ denoting the voltage amplitude of the main rf system, $r_v$ and $r_h$ the voltage and harmonic number ratios of the higher-harmonic to the main rf system, and $\Phi_2$ their relative phase.
The SHRF system is recovered for $r_v = 0$.
Throughout this paper, we consider a non-accelerating bucket above transition energy, $\phi_{s0} = \pi$.
Two settings of the relative phase are of practical interest.
In BSM, the voltage slopes of the two rf systems add at the bunch center and increase the focusing, whereas in BLM they subtract and reduce it.
For even $r_h$, BSM corresponds to $\Phi_2 = \pi$ and BLM to $\Phi_2 = 0$, and vice versa for odd $r_h$.
The equations of motion, Eqs.~\eqref{eq:eom_phi} and \eqref{eq:eom_dE}, can be combined into $\ddot{\phi} = -\omega_{s0}^2\, dU_t/d\phi$, with the angular frequency of small-amplitude synchrotron oscillations in the SHRF system,
\begin{equation}
    \omega_{s0}^2 = -\frac{h\omega_0^2\,\eta\, q V_0 \cos\phi_{s0}}{2\pi\beta^2 E_0},
    \label{eq:ws0}
\end{equation}
and the total potential
\begin{equation}
    U_t(\phi) = \frac{1}{V_0\cos\phi_{s0}} \int_0^{\phi} \left[V_t(\phi') - V_t(0)\right] d\phi'.
    \label{eq:Ut}
\end{equation}
In the DHRF system, the higher-harmonic voltage modifies the focusing at the bunch center, and the small-amplitude synchrotron frequency scales to
\begin{equation}
    \omega_{s0,\mathrm{DHRF}} = \omega_{s0}\sqrt{1 \pm r_v r_h},
    \label{eq:ws0_drf}
\end{equation}
where the upper sign corresponds to BSM and the lower sign to BLM.

For the stability analysis, it is convenient to move from the coordinates $(\phi, \Delta E)$ to the energy $\mathcal{E}$ and the phase $\psi$ of the synchrotron oscillation, defined as~\cite{Ivanov, Shaposhnikova1994}
\begin{equation}
    \mathcal{E} = \frac{\dot{\phi}^2}{2\omega^2_{s0}} + U_t(\phi) \quad\text{and}
    \label{eq:E}
\end{equation}
\begin{equation}
    \psi = \operatorname{sgn}(\eta \Delta E)\, \frac{\omega_s(\mathcal{E})}{\sqrt{2}\, \omega_{s0}} \int_{\phi_{+}(\mathcal{E})}^{\phi} \frac{d\phi'}{\sqrt{\mathcal{E} - U_t(\phi')}}.
    \label{eq:psi}
\end{equation}
In the $\{\mathcal{E},\psi\}$-plane, the unperturbed motion is simply $\dot{\mathcal{E}} = 0$ and $\dot{\psi} = \omega_s(\mathcal{E})$.
The angular synchrotron frequency $\omega_s(\mathcal{E})$ can be calculated from Eq.~\eqref{eq:E}:
\begin{equation}
    \omega_s(\mathcal{E}) = \sqrt{2}\,\pi\,\omega_{s0} \left[\int_{\phi_{-}(\mathcal{E})}^{\phi_{+}(\mathcal{E})} \frac{d\phi'}{\sqrt{\mathcal{E} - U_t(\phi')}}\right]^{-1},
    \label{eq:Ts}
\end{equation}
where $\phi_{-}(\mathcal{E})$ and $\phi_{+}(\mathcal{E})$ are the turning points of the trajectory, $U_t(\phi_{\pm}) = \mathcal{E}$.

A stationary particle distribution $\mathcal{F}$ depends only on $\mathcal{E}$ and not on $\psi$.
We assume bunches with a distribution function of the binomial family,
\begin{equation}
\label{eq:dist}
    \mathcal{F}(\mathcal{E}) = \frac{1}{2\pi\omega_{s0} A_N} \left(1 - \frac{\mathcal{E}}{\mathcal{E}_{\mathrm{max}}}\right)^\mu,
\end{equation}
where $\mathcal{E}_{\mathrm{max}}$ is given by the maximum energy of synchrotron oscillations in the bunch.
Depending on the tail form factor $\mu$, this family describes bunch shapes ranging from a water-bag ($\mu = 0$) to a Gaussian ($\mu \rightarrow \infty$) distribution.
Integrating Eq.~\eqref{eq:dist} over $\dot{\phi}$ with $\mathcal{E}$ from Eq.~\eqref{eq:E} yields the unperturbed line density
\begin{align}
    \lambda(\phi) &= \int_{-\infty}^{\infty} \mathcal{F}\, d\dot{\phi} \nonumber\\
    &= \sqrt{\frac{\mathcal{E}_{\mathrm{max}}}{2\pi}}\, \frac{\Gamma(\mu + 1)}{A_N\, \Gamma(\mu + 3/2)} \left[1 - \frac{U_t(\phi)}{\mathcal{E}_{\mathrm{max}}}\right]^{\mu + 1/2},
    \label{eq:lambda}
\end{align}
with the gamma function $\Gamma$.
The normalization factor $A_N$ ensures $\int_{-\pi h}^{\pi h} \lambda(\phi)\, d\phi = 1$.
The half bunch length in radians, $\phi_{\mathrm{max}}$, is the turning point of the particles with the maximum energy, $\phi_{\mathrm{max}} = \phi_{+}(\mathcal{E}_\mathrm{max})$, and is related to the full bunch length by $\tau_\mathrm{full} = 2\phi_{\mathrm{max}}/(h\omega_0)$.

\subsection{Linearized Vlasov equation}
A small perturbation $\tilde{\mathcal{F}}(\mathcal{E}, \psi, t)$ is now added to the stationary distribution.
Via the longitudinal impedance $Z(\omega)$, it induces a perturbed voltage $\tilde{V}_\mathrm{ind}$ with the corresponding perturbed potential $\tilde{U}_\mathrm{ind}$.
Linearized in the perturbed quantities, the Vlasov equation in the variables $\{\mathcal{E}, \psi\}$ reads~\cite{Vlasov1968, Lebedev2, Shaposhnikova1994}
\begin{equation}
    \left[\frac{\partial}{\partial t} + \omega_s(\mathcal{E}) \frac{\partial}{\partial \psi}\right] \tilde{\mathcal{F}} = \omega_s(\mathcal{E})\, \frac{\partial \tilde{U}_\mathrm{ind}}{\partial \psi}\, \frac{d\mathcal{F}}{d\mathcal{E}}.
    \label{eq:vlasov}
\end{equation}
The left-hand side describes the free rotation of the perturbation in phase space, and the right-hand side the collective force, proportional to the beam intensity and to the gradient of the stationary distribution.

With $M$ equidistant bunches, the phase advance from bunch to bunch is $2\pi l/M$, where $l = 0, 1, \dots, M-1$ is the coupled-bunch mode number~\cite{Chao}.
In the sum over all bunches, only the revolution harmonics $k = pM + l$, with integer $p$, of the perturbed line density $\tilde{\lambda}^l_k$ remain non-zero.
Since the perturbation is periodic in $\psi$, it can be expanded into azimuthal modes,
\begin{equation}
    \tilde{\mathcal{F}}^l(\mathcal{E}, \psi, t) = e^{i\Omega t} \sum_{m=-\infty}^{\infty} \tilde{\mathcal{F}}^l_m(\mathcal{E}, \Omega)\, e^{-im\psi},
    \label{eq:fourier}
\end{equation}
where $m$ defines the type of intra-bunch oscillation ($|m| = 1$ dipole, $|m| = 2$ quadrupole, etc.), and $\Omega$, with $\operatorname{Re}(\Omega)>0$, is the complex frequency of the mode.
The same expansion applied to $\tilde{U}_\mathrm{ind}$, Eq.~\eqref{eq:vlasov} results in
\begin{equation}
    \tilde{\mathcal{F}}^l_m(\mathcal{E}, \Omega) = -\omega_s(\mathcal{E})\, \frac{d\mathcal{F}}{d\mathcal{E}}\, \frac{m\, \tilde{U}^l_{\mathrm{ind},m}(\mathcal{E}, \Omega)}{\Omega - m\omega_s(\mathcal{E})}.
    \label{eq:vlasov_sol}
\end{equation}
for each azimuthal mode.
Solutions with real $\Omega$ inside the incoherent bands, $m \cdot \min[\omega_s (\mathcal{E})] \leq \Omega \leq m \cdot \max[\omega_s (\mathcal{E})]$, are van Kampen modes~\cite{vanKampen1955, vanKampen1957, Burov2010}.
Their superposition decoheres due to the synchrotron frequency spread~\cite[App.]{Chin1983}.
An instability, defined by $\operatorname{Im}(\Omega) < 0$, requires a mode for which the induced potential in Eq.~\eqref{eq:vlasov_sol} is generated self-consistently by the perturbation itself.

\subsection{Lebedev equation}
The coherent modes of a bunched beam follow from a self-consistent set of equations first formulated by Lebedev~\cite{Lebedev1, Lebedev2}.
The derivation outlined here follows Ref.~\cite{Karpov2024}.
The harmonics of the perturbed line density are obtained by projecting the perturbed distribution function onto the $\phi$ axis and Fourier transforming the resulting line density,
\begin{equation}
    \tilde{\lambda}^l_k(\Omega) = \frac{\omega_{s0}^2}{2\pi h} \int_{-\pi}^{\pi} d\psi \int_0^{\mathcal{E}_{\mathrm{max}}} \frac{\tilde{\mathcal{F}}^l(\mathcal{E}, \psi, \Omega)}{\omega_s(\mathcal{E})}\, e^{-ik\phi(\mathcal{E}, \psi)/h}\, d\mathcal{E}.
    \label{eq:lambda_k}
\end{equation}
Each harmonic induces the voltage
\begin{equation}
    \tilde{V}^l_k = -q N_p M h\omega_0 Z_k(\Omega)\, \tilde{\lambda}^l_k(\Omega)
\end{equation}
 where $Z_k(\Omega) = Z(k\omega_0 + \Omega)$ is the impedance at the corresponding synchrotron sideband.
 After integration according to Eq.~\eqref{eq:Ut}, the azimuthal harmonics of the perturbed induced potential become
\begin{equation}
    \tilde{U}^l_{\mathrm{ind},m}(\mathcal{E}, \Omega) = \frac{i\zeta M}{\cos\phi_{s0}} \sum_{k=-\infty}^{\infty} \frac{Z_k(\Omega)}{k}\, \tilde{\lambda}^l_k(\Omega)\, I_{mk}(\mathcal{E}),
    \label{eq:Uind_m}
\end{equation}
with the normalized intensity parameter~\cite{Karpov2021, Karpov2024}
\begin{equation}
    \zeta = \frac{qN_p h^2 \omega_0}{V_0},
    \label{eq:zeta}
\end{equation}
which has the dimension of an admittance.
It allows the results to be transferred to other synchrotrons.
The spectral functions~\cite{Lebedev2, Shaposhnikova1994},
\begin{align}
    I_{mk}(\mathcal{E}) &= \frac{1}{2\pi} \int_{-\pi}^{\pi} e^{ik\phi(\mathcal{E}, \psi)/h + im\psi}\, d\psi ,
    \label{eq:Imk}
\end{align}
 describe how strongly particles with the oscillation energy $\mathcal{E}$ couple the azimuthal mode $m$ to the line-density harmonic $k$.
 For the numerical evaluation, the form obtained from integration by parts is more convenient~\cite{Shaposhnikova1994},
\begin{equation}
    I_{mk}(\mathcal{E}) = \frac{ik}{\pi h m} \int_{\phi_{-}(\mathcal{E})}^{\phi_{+}(\mathcal{E})} e^{ik\phi/h} \sin\left[m\psi(\mathcal{E}, \phi)\right] d\phi,
    \label{eq:Imk_num}
\end{equation}
with $\psi(\mathcal{E}, \phi)$ given by Eq.~\eqref{eq:psi} on the branch $0 \leq \psi \leq \pi$.

With Eqs.~\eqref{eq:vlasov_sol} and \eqref{eq:Uind_m}, the projection in Eq.~\eqref{eq:lambda_k} becomes a closed system for the line-density harmonics.
Combining the terms with $\pm m$ gives the Lebedev equation,
\begin{equation}
    \tilde{\lambda}_{k'}^l(\Omega) = \frac{\zeta M}{h\cos\phi_{s0}} \sum_{k=-\infty}^{\infty} G_{k'k}(\Omega) \frac{Z_k(\Omega)}{k} \tilde{\lambda}_k^l(\Omega)\text{,}
    \label{eq:lebedev}
\end{equation}
with the matrix elements
\begin{align}
      & G_{k'k}(\Omega) = \nonumber\\
      & -2i \omega^2_{s0} \sum_{m=1}^{\infty} \int_{0}^{\mathcal{E}_{\mathrm{max}}} \frac{\mathcal{H}_{m,k'k}(\mathcal{E})\, \omega_s(\mathcal{E})}{\Omega^2/m^2 - \omega_s^2(\mathcal{E})}\, d\mathcal{E},
\label{eq:gpk}
\end{align}
and
\begin{equation}
    \mathcal{H}_{m,k'k}(\mathcal{E}) = I_{mk'}(\mathcal{E})\, I^*_{mk}(\mathcal{E})\, \frac{d\mathcal{F}(\mathcal{E})}{d\mathcal{E}}.
    \label{eq:Hmpk}
\end{equation}
Since $G_{k'k}$ describes the response of the beam at the harmonic $k'$ to an excitation at the harmonic $k$, it is also referred to as the beam transfer matrix~\cite{Shaposhnikova1994}.
Equation~\eqref{eq:lebedev} separates the ingredients of the stability problem: the intensity enters through $\zeta$, the impedance through $Z_k$, and the rf system and the other bunch parameters through $G_{k'k}$.

A non-trivial solution of Eq.~\eqref{eq:lebedev} exists if
\begin{equation}
\label{eq:det}
    \det\left| \delta_{k'k} - \frac{\zeta M}{h\cos\phi_{s0}} G_{k'k}(\Omega) \frac{Z_k(\Omega)}{k} \right| = 0,
\end{equation}
where $\delta_{k'k}$ is the Kronecker delta.
The instability threshold $\zeta_\mathrm{th}$ is the lowest intensity for which a solution with $\operatorname{Im}(\Omega) \rightarrow 0^-$ appears.
In the general case, the infinite matrix has to be truncated and Eq.~\eqref{eq:det} must be solved numerically.

Many impedance sources in accelerators are well described by the resonator model,
\begin{equation}
    Z(\omega) = \frac{R}{1 + iQ\left(\omega/\omega_r - \omega_r/\omega\right)},
    \label{eq:resonator}
\end{equation}
where $R$ is the shunt impedance, $\omega_r = 2\pi f_r$ the angular resonant frequency, and $Q$ the quality factor of the resonance.
Quality factors $Q \sim 1$ and $Q \gg 1$ correspond to broadband and narrowband impedances, respectively.
Broadband impedances act on many harmonics, and their reactive part leads to the loss of Landau damping~\cite{hp, Balbekov1990, Karpov2021}, whereas narrowband impedances, e.g., the HOMs of rf cavities, couple consecutive bunches and drive CBI.
The 3~dB bandwidth of the resonator, $\Delta f_r = f_r/Q$, is restricted to
\begin{equation}
    \Delta f_r \ll M f_0 \quad \text{and} \quad  \Delta f_r \ll \left|f_r - \frac{pMf_0}{2} \right|
    \label{eq:f_restriction}
\end{equation}
for any integer $p$.
If only one such narrowband impedance is present, only the matrix element with $k = k' = k_\mathrm{nb} = \lfloor\omega_r/\omega_0\rceil$ (rounding to the nearest integer) contributes to the determinant in Eq.~\eqref{eq:det}, which reduces to a scalar equation for the intensity threshold of the mode $l = k_\mathrm{nb} \bmod M$~\cite{Ivanov}:
\begin{equation}
\label{eq:zeta_th}
    \zeta_{\mathrm{th}} = \frac{k_\mathrm{nb}\, h\cos\phi_{s0}}{Z_{k_\mathrm{nb}}(\Omega)\, G_{k_\mathrm{nb} k_\mathrm{nb}}(\Omega)\, M}.
\end{equation}
Equation~\eqref{eq:zeta_th} can be solved in two ways: semi-analytically with the SD method~\cite{Ivanov}, which is valid for arbitrary bunch lengths and rf waveforms, and analytically with the small-angle approximation for short bunches.

\subsection{Stability diagram}
The SD is the contour of $G_{k_\mathrm{nb} k_\mathrm{nb}}(\Omega)/\cos\phi_{s0}$ in the complex plane, obtained by varying the real part of $\Omega$ over the synchrotron sideband in the limit $\operatorname{Im}(\Omega) \rightarrow 0^-$.
It depends solely on the properties of the beam and the rf system, while the impedance enters through the right-hand side of the rearranged Eq.~\eqref{eq:zeta_th},
\begin{equation}
    G_{k_\mathrm{nb} k_\mathrm{nb}}(\Omega)/\cos\phi_{s0} = k_\mathrm{nb} h/[\zeta_\mathrm{th} M Z_{k_\mathrm{nb}}(\Omega)] \text{.}
\label{eq:zeta_th_lhs_rhs}
\end{equation}

First, the left-hand side is evaluated.
Since the integrand of Eq.~\eqref{eq:gpk} contains the pole $1/[\Omega - m\omega_s(\mathcal{E})]$, the integral is evaluated with the Sokhotski--Plemelj rule,
\begin{equation}
    \lim_{\epsilon \rightarrow 0^+} \frac{1}{x - i\epsilon} = \mathcal{P}\frac{1}{x} + i\pi\delta(x),
\end{equation}
where $\mathcal{P}$ denotes the Cauchy principal value and $\delta$ the Dirac delta function.
For $\Omega > 0$, this yields
\begin{equation}
    \operatorname{Re}[G_{k_\mathrm{nb} k_\mathrm{nb}}(\Omega)] = \pi\omega_{s0}^2 \sum_{m=1}^{\infty} \sum_{\mathcal{E}_m} \frac{\mathcal{H}_{m,k_\mathrm{nb} k_\mathrm{nb}}(\mathcal{E}_m)}{\left|d\omega_s/d\mathcal{E}\right|_{\mathcal{E}=\mathcal{E}_m}} \quad\text{and}
    \label{eq:gpk_real}
\end{equation}
\begin{align}
    & \operatorname{Im}[G_{k_\mathrm{nb} k_\mathrm{nb}}(\Omega)] = \nonumber\\
    & -2\omega_{s0}^2 \sum_{m=1}^{\infty} m^2\, \mathcal{P}\!\!\int_{0}^{\mathcal{E}_{\mathrm{max}}} \frac{\mathcal{H}_{m,k_\mathrm{nb} k_\mathrm{nb}}(\mathcal{E})\, \omega_s(\mathcal{E})}{\Omega^2 - m^2\omega_s^2(\mathcal{E})}\, d\mathcal{E},
    \label{eq:gpk_imag}
\end{align}
where $\mathcal{H}_{m,k_\mathrm{nb} k_\mathrm{nb}}(\mathcal{E}) = |I_{m k_\mathrm{nb}}(\mathcal{E})|^2\, d\mathcal{F}(\mathcal{E})/d\mathcal{E}$ follows from Eq.~\eqref{eq:Hmpk}.
The inner sum in Eq.~\eqref{eq:gpk_real} runs over all resonant energies $\mathcal{E}_m(\Omega)$ that fulfill $\Omega = m\omega_s(\mathcal{E}_m)$.
For a monotonic $\omega_s(\mathcal{E})$, there is at most one such energy per azimuthal mode, while several can exist if $\omega_s(\mathcal{E})$ is non-monotonic.

\begin{figure}[!htb]
    \centering
    \includegraphics[width=\columnwidth]{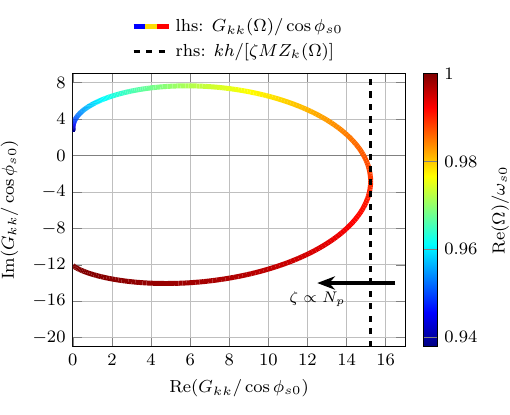}
    \caption{Visualization of Eq.~\eqref{eq:zeta_th_lhs_rhs} following Ref.~\cite{Ivanov}.
    The intensity parameter $\zeta$ shifts the vertical line of the right-hand side horizontally, toward or away from the stability diagram.}
    \label{fig:SD_SRF_phi2_mu5_fine}
\end{figure}

The right-hand side of Eq.~\eqref{eq:zeta_th_lhs_rhs} is a vertical line in the complex plane at $k_\mathrm{nb} h/(\zeta M R)$ (Fig.~\ref{fig:SD_SRF_phi2_mu5_fine}): the real part of the admittance $1/Z(\omega)$ of the resonator in Eq.~\eqref{eq:resonator} is constant, while the imaginary part diverges for $\omega \rightarrow 0$ or $\omega\rightarrow\infty$.

Due to the complicated frequency dependence of the whole equation, a sufficient stability condition with $G_{k_\mathrm{nb} k_\mathrm{nb}}(\Omega)/\cos\phi_{s0} < k_\mathrm{nb} h/[\zeta M Z_{k_\mathrm{nb}}(\Omega)]$ is suggested in Ref.~\cite{Ivanov}.
Further, it is argued that, with
\begin{equation}
    f_0\ll\Delta f_r \text{,}
    \label{eq:f_restriction_2}
\end{equation} 
in addition to Eq.~\eqref{eq:f_restriction}, the condition becomes necessary.
The impedance is then finely sampled by the spectral components of the beam, such that one beam harmonic $k$ and frequency $\Omega$ always fulfill Eq.~\eqref{eq:zeta_th_lhs_rhs} at $\max\{\operatorname{Re}[G_{k_\mathrm{nb} k_\mathrm{nb}}(\Omega)/\cos\phi_{s0}]\}$, resulting in the threshold condition
\begin{equation}
    \zeta_\mathrm{th} =\frac{k_\mathrm{nb} h}{M R \max\{\operatorname{Re}[G_{k_\mathrm{nb} k_\mathrm{nb}}(\Omega)/\cos\phi_{s0}]\}}.
    \label{eq:zeta_maxre}
\end{equation}

\subsection{Small-angle approximation}
\label{sec:saa}
Since Eqs.~\eqref{eq:gpk_real} and \eqref{eq:gpk_imag} can, in general, only be evaluated numerically, approximations for short bunches were derived by different authors.

For short bunches, the voltage waves of the main and higher-harmonic rf systems at the center of the bucket can be expanded in a Taylor series, keeping only the contributions of the first and third orders.
This expansion, the SAA, simplifies the terms $I_{mk}(\mathcal{E})$ and $\omega_{s}(\mathcal{E})$ in Eq.~\eqref{eq:gpk}.
In SHRF, the synchrotron frequency is reduced to its linear dependence on the energy, $\omega_s(\mathcal{E}) \approx \omega_{s0}(1 - \mathcal{E}/8)$, and the spectral functions are approximated by Bessel functions of the first kind, $I_{mk}(\mathcal{E}) \approx i^m J_m[k\phi_a(\mathcal{E})/h]$, with the oscillation amplitude $\phi_a = \sqrt{2\mathcal{E}}$, the SAA value of the turning point $\phi_{+} = |\phi_{-}|$~\cite{Ivanov}.
For binomial distributions with $\mu \geq 1$, the dipole mode has the lowest threshold, and its approximate CBI threshold in SHRF was derived in Refs.~\cite{IvanFCC, Karpov2024}:
\begin{equation}
    \zeta_{\mathrm{th, SHRF}}= \frac{h\, \phi^4_{\mathrm{max}}\, k_\mathrm{nb}}{16 \mu (\mu + 1) M R} \min_{x\in[0,1]}\left[\frac{(1-x)^{1-\mu}}{J^2_{1}\left(k_\mathrm{nb}\, \phi_{\mathrm{max}} \sqrt{x}/h\right)}\right].
    \label{eq:srf}
\end{equation}
Here, $x = \mathcal{E}/\mathcal{E}_\mathrm{max}$, so that $\phi_a = \phi_\mathrm{max}\sqrt{x}$.
The minimum corresponds to the maximum of $\operatorname{Re}(G_{k_\mathrm{nb} k_\mathrm{nb}}/\cos\phi_{s0})$ in the SD.

For DHRF in BSM, the SAA yields the oscillation amplitude $\phi_a = \sqrt{2\mathcal{E}/(1 + r_v r_h)}$ and the synchrotron frequency~\cite{Balbekov1987}
\begin{equation}
    \omega_s(\mathcal{E}) \approx \omega_{s0}\sqrt{1 + r_v r_h} \left[1 - \frac{\mathcal{E}}{8}\, \frac{1 + r_v r_h^3}{(1 + r_v r_h)^2}\right].
    \label{eq:ws_saa_bsm}
\end{equation}

For short bunches and certain particle distributions, Ref.~\cite{Balbekov1987} derived the CBI threshold in BSM relative to SHRF:
\begin{equation}
    \zeta_{\mathrm{th, BSM}} = \left(1 + r_{v}r_{h}^3\right) \zeta_{\mathrm{th, SHRF}} \text{.}
    \label{eq:scale_bsm}
\end{equation}
The same factor was found for the loss of Landau damping in BSM~\cite{Intelisano2025}.
In Section~\ref{sec:drf_saa}, we combine this factor with the BLM form of Ref.~\cite{Mauro} and discuss it for arbitrary $r_v$ and $r_h$.

\begin{figure*}[!htb]
    \centering
    \includegraphics*[width=\textwidth]{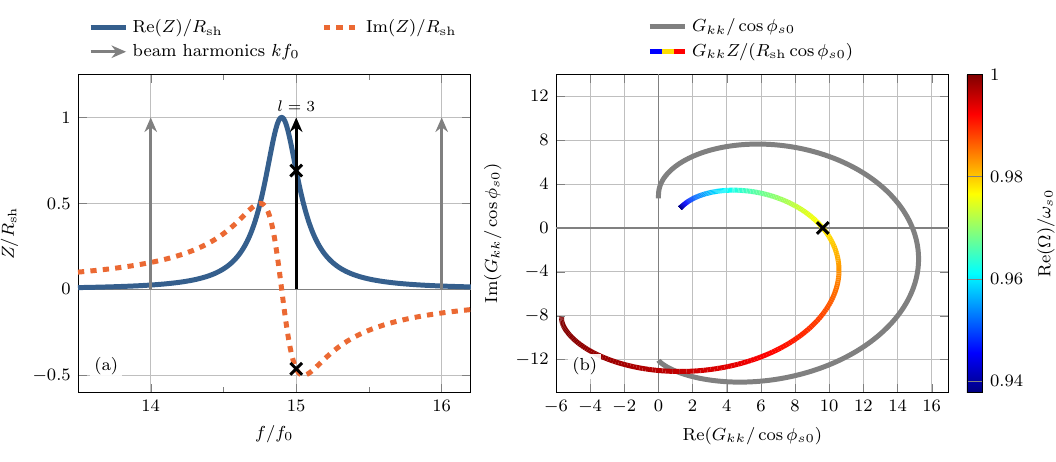}
    \caption{Threshold calculation for a known impedance source.
    (a) Example placement of the impedance close to beam harmonic $k=15$ with $f_r = 14.9 f_0$.
    (b) SD from Fig.~\ref{fig:SD_SRF_phi2_mu5_fine}, scaled and rotated due to the impedance at the beam harmonic $k=15$.
    The intensity threshold is given by the zero crossing of the modified SD.}
    \label{fig:SD_concrete_example}
\end{figure*}

\section{Methodology}
\label{sec:threshold}
The intensity threshold of Eq.~\eqref{eq:zeta_th} depends on the impedance at the frequency of the unstable mode and thus on the frequency offset between the resonance and the beam harmonics.
An assessment of $\zeta_\mathrm{th}$ that does not refer to a specific impedance source requires a threshold independent of this frequency offset.
In this section, we first evaluate Eq.~\eqref{eq:zeta_th} for a known impedance, then re-derive the threshold condition of Eq.~\eqref{eq:zeta_maxre} for an arbitrary impedance and discuss its range of validity.

To allow fast cross-checks with macroparticle simulation tools, we define a scaled model of the CERN Super Proton Synchrotron (SPS) with a harmonic number of 12 instead of 4620, keeping the rf frequency and the synchrotron tune unchanged.
Its characteristics are given in Table~\ref{tab:machines}.
Unless stated otherwise, all examples and thresholds refer to this scaled model.
All results are general, since they can be rescaled to other synchrotrons with the same normalized beam and rf parameters owing to the analytical nature of the Lebedev equation and the definition of $\zeta$ in Eq.~\eqref{eq:zeta}.
All buckets of the scaled model are filled, $M = h = 12$, and the resonator has $R = 1$~M$\Omega$ and $f_r = k_\mathrm{nb} f_0$.
The intensity thresholds are given as the number of particles per bunch, $N_{p,\mathrm{th}}$, obtained from $\zeta_\mathrm{th}$ with Eq.~\eqref{eq:zeta} and the parameters of the scaled model.

\begin{table}[!hbt]
   \caption{Parameters of the SPS at flat top and of the scaled model.
   The latter has a harmonic number smaller by a factor of 385, with $f_\mathrm{rf}$, $Q_{s0}$, and $V_0$ unchanged.}
   \begin{ruledtabular}
   \begin{tabular}{lcc}
       Parameter & SPS & Scaled model \\
       \hline
          Rf frequency, $f_\mathrm{rf}$ (MHz)      & \multicolumn{2}{c}{200.39} \\
          Synchrotron tune, $Q_{s0}$        & \multicolumn{2}{c}{0.0045} \\
          Rf voltage, $V_0$ (MV)                   & \multicolumn{2}{c}{6.0} \\[4pt]
          Harmonic number, $h$                     & 4620    & 12 \\
          Circumference (m)                        & 6911.55 & 17.93 \\
          Momentum (GeV/$c$)                       & 400     & 20.36 \\
          Transition gamma                         & 23.225  & 5.109 \\

   \end{tabular}
   \end{ruledtabular}
   \label{tab:machines}
\end{table}

\subsection{Known impedance}
If $Z_{k_\mathrm{nb}}(\Omega)$ is precisely known, the threshold is calculated with Eq.~\eqref{eq:zeta_th}.
An example of this procedure is given in Fig.~\ref{fig:SD_concrete_example}.
The intensity threshold $\zeta_\mathrm{th}$ is inversely proportional to the largest positive real value of the product $G_{k_\mathrm{nb} k_\mathrm{nb}}(\Omega)Z_{k_\mathrm{nb}}(\Omega)/\cos\phi_{s0}$ and can therefore be obtained from the zero crossing ($\operatorname{Im}[G_{k_\mathrm{nb} k_\mathrm{nb}}(\Omega)Z_{k_\mathrm{nb}}(\Omega)/\cos\phi_{s0}]=0$) of the scaled and rotated SD.
The impact of the impedance on the modified SD is a case-dependent interplay of the SD shape and the position of the beam harmonic on the impedance slope.

To remove the dependence on the frequency offset between the beam harmonic and the resonance, we adopt the threshold condition of Ref.~\cite{Ivanov} stated in Eq.~\eqref{eq:zeta_maxre}.
In the following, we re-derive that intensity threshold condition in a slightly different manner to motivate its application to an arbitrary impedance.
\subsection{Arbitrary impedance: phase-conjugate threshold}
 \begin{figure*}[!htb]
    \centering
    \includegraphics*[width=\textwidth]{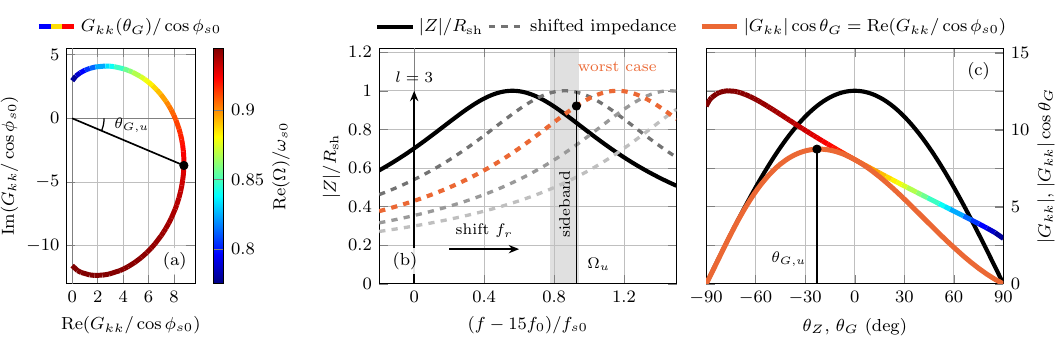}
    \caption{Worst possible frequency offset between resonance and beam harmonic for the scaled model in BLM with $r_v=0.1$, $r_h=4$, $\mu=2$, $\phi_\mathrm{max}=1$, and an example impedance with $Q=3000$.
    (a) SD with $\theta_{G,u}$.
    (b) Illustration of the impedance shift over the synchrotron sideband; the worst case is marked.
    (c) Impedance, SD, and their product as functions of the angles $\theta_Z$ and $\theta_G$.}
    \label{fig:SD_impedance_angle_BLM_rv0p1_Q3000}
\end{figure*}

 For a general and at the same time conservative assessment of $\zeta_\mathrm{th}$, we look for the largest real value that the product $Z_k(\Omega)\, G_{kk}(\Omega)/\cos\phi_{s0}$ can take.
 We assume an arbitrary narrowband impedance in the vicinity of beam harmonic $k$.
 We express the resonator model from Eq.~\eqref{eq:resonator} by its phase angle in the complex plane, $\theta_Z = \arg Z$, which gives $|Z| = R \cos\theta_Z$ and thus
 \begin{equation}
    Z(\theta_Z) = R \cos\theta_Z\, e^{i\theta_Z},
    \label{eq:Z_theta}
 \end{equation}
 independent of $Q$, with only $f_r \approx k f_0$ as a soft condition.
 Similarly, we express the SD by its phase angle, $G_{kk}/\cos\phi_{s0} = |G_{kk}|\, e^{i\theta_G}$.
 The product is real for $\theta_Z=-\theta_G$, and then
 \begin{equation}
    \frac{Z\, G_{kk}}{\cos\phi_{s0}} = R \cos\theta_G\, |G_{kk}| =R\, \operatorname{Re}\left(\frac{G_{kk}}{\cos\phi_{s0}}\right).
    \label{eq:ZG_real}
 \end{equation}
 Figure~\ref{fig:SD_impedance_angle_BLM_rv0p1_Q3000}(c) illustrates Eqs.~\eqref{eq:Z_theta} and \eqref{eq:ZG_real}.
 Choosing the phase-conjugate impedance, $\theta_Z = -\theta_G$, places each part of the sideband, given by $\Omega$, at its worst possible position on the impedance slope.
 Thus, the whole sideband is in resonance and yields real thresholds.
 The lowest threshold follows from the maximum of these values, which is the condition formulated in Ref.~\cite{Ivanov}:
 \begin{equation}
    \zeta_\mathrm{th} \propto 1/\{R\cdot\max[\operatorname{Re}(G_{kk}/\cos\phi_{s0})]\}  \text{.}
 \end{equation}
 
 Next, we denote by $\Omega_u$ the frequency at which $\operatorname{Re}(G_{kk}/\cos\phi_{s0})$ is maximal and define the corresponding phase angle,
 \begin{equation}
    \theta_{G,u} = \arg[G_{kk}(\Omega_u)/\cos\phi_{s0}] .
 \end{equation}
 This is the phase angle of the SD at which the threshold is lowest, as marked in Figs.~\ref{fig:SD_impedance_angle_BLM_rv0p1_Q3000}(a) and \ref{fig:SD_impedance_angle_BLM_rv0p1_Q3000}(c).
 The subscript u refers to the unstable mode.
 For $\theta_{G,u} \approx 0$, the beam response is resistive.
 The larger $|\theta_{G,u}|$, the more inductive ($\theta_{G,u} > 0$) or capacitive ($\theta_{G,u} < 0$) it becomes.
 Consequently, the worst position for a beam with an inductive response is on the capacitive slope of the impedance, and vice versa.

  Figure~\ref{fig:SD_impedance_angle_BLM_rv0p1_Q3000} summarizes the phase-conjugate approach for one synchrotron sideband and an impedance with an arbitrary frequency offset, represented by a shifting $f_r$ in Fig.~\ref{fig:SD_impedance_angle_BLM_rv0p1_Q3000}(b).
  Since the shift covers every frequency offset, Eq.~\eqref{eq:zeta_maxre} gives the lowest threshold over all possible $f_r$.
  Equation~\eqref{eq:zeta_maxre} is therefore a sufficient condition, as stated in Ref.~\cite{Ivanov}.
  
\begin{figure*}[!htb]
    \centering
    \includegraphics*[width=\textwidth]{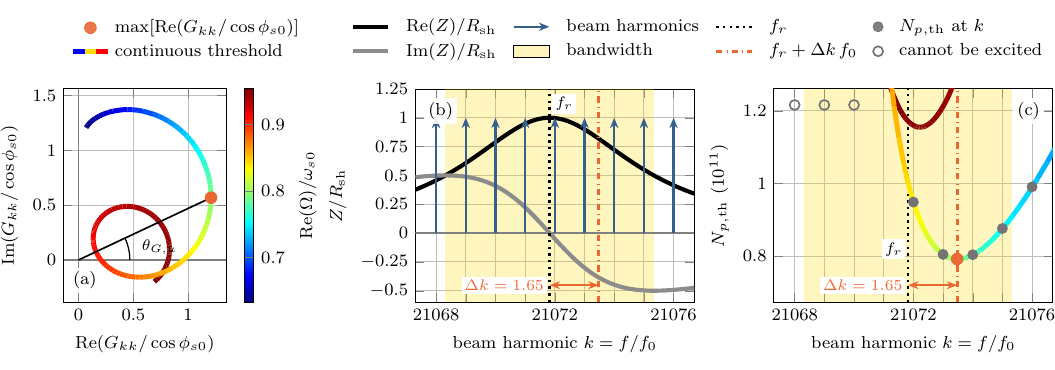}
    \caption{Interplay of the HOM at 914~MHz in the cavity system of the SPS at CERN and a beam in BLM with $r_h=4$, $r_v=0.15$, $\mu=1.5$, and $\phi_\mathrm{max}=1.1$ (SD computed for $-\operatorname{Im}(\Omega)/\omega_{s0} = 6.4\times10^{-3}$; see Section~\ref{sec:growth}).
    (a) SD with $\theta_{G,u}$ at $\max\{\operatorname{Re}[G_{kk}(\Omega)/\cos\phi_{s0}]\}$.
    (b) Impedance slope ($f_r=914$~MHz and $Q=3000$) and the beam harmonics of the SPS fixed-target beam at flat top.
    (c) Intensity threshold vs beam harmonic $k$.}
    \label{fig:apply_pc_SPS}
\end{figure*}

  Figure~\ref{fig:apply_pc_SPS} illustrates a scenario in which Eq.~\eqref{eq:f_restriction_2} is also fulfilled.
  To present a realistic example, we choose the HOM at 914~MHz in the 200~MHz cavity system of the SPS, whose bandwidth of around 300~kHz covers about seven revolution harmonics.
  Because the impedance is sampled this finely, a beam harmonic always lies close to its worst position, and Eq.~\eqref{eq:zeta_maxre} gives the threshold with high accuracy.
  Even then, Eq.~\eqref{eq:zeta_maxre} is, strictly speaking, not a necessary condition as stated in Ref.~\cite{Ivanov}, but an approximation that becomes exact for $f_0/\Delta f_r \rightarrow 0$.

  With $\theta_Z = -\theta_{G,u}$, the worst position is located within the impedance bandwidth if $|\theta_{G,u}| \leq 45^\circ$.
  This is the case for 99\% of the 111\,600 SDs of the scan in Table~\ref{tab:great_scan} for $m=1$.
  In nearly all cases, the most unstable beam harmonic therefore lies within the impedance bandwidth, as one would expect.
  There are, however, rare combinations of rf settings and beam properties for which an impedance would cause a CBI outside its own bandwidth.

  The $\operatorname{Re}(G_{kk}/\cos\phi_{s0})$ curve in Fig.~\ref{fig:SD_impedance_angle_BLM_rv0p1_Q3000}(c) and the intensity threshold curve in Fig.~\ref{fig:apply_pc_SPS}(c) do not depend on $f_r$ or $Q$, since every part of the sideband of beam harmonic $k$ is placed at its worst position on the impedance slope.
  If $f_r$ and $Q$ are known, the offset from the resonance at which a beam harmonic has the lowest threshold, $\Delta k$, in units of $f_0$, can be calculated via
  \begin{equation}
    \Delta k = \frac{f_r}{f_0}\Big(\frac{\tan\theta_{G,u} + \sqrt{\tan^2\theta_{G,u}+4Q^2}}{2Q}-1\Big).
    \label{eq:delta_k}
\end{equation}

\pagebreak
Figures~\ref{fig:apply_pc_SPS}(b) and \ref{fig:apply_pc_SPS}(c) illustrate this by marking the resonance at $k_r = f_r/f_0$ and the worst position of a beam harmonic at $k_r + \Delta k$.
In general, neither is an integer.
The most unstable beam harmonic is therefore one of the two harmonics adjacent to $k_r + \Delta k$.
We write $k_r$ for an arbitrary impedance and $k_\mathrm{nb}$ for a known one.
For the default resonator of the scaled model, $f_r = k_\mathrm{nb} f_0$, so that $k_r = k_\mathrm{nb}$.

In summary, due to its conservative and general (since impedance-independent) nature, the threshold condition from Eq.~\eqref{eq:zeta_maxre} serves as the criterion for the general assessment in Sections~\ref{sec:growth} and \ref{sec:scan}.
There, we replace $k_\mathrm{nb}$ by $k_r$:
\begin{equation}
    \zeta_\mathrm{th} =\frac{k_r h}{M R \max\{\operatorname{Re}[G_{k_r k_r}(\Omega)/\cos\phi_{s0}]\}}.
    \label{eq:zeta_maxre_kr}
\end{equation}
The accuracy of the stated thresholds is very high if, in addition to the conditions in Eq.~\eqref{eq:f_restriction}, also Eq.~\eqref{eq:f_restriction_2} is valid.
\section{Finite growth rate}
\label{sec:growth}
Usually, SDs are calculated for $\operatorname{Im}(\Omega) \rightarrow 0^-$~\cite{Ivanov}, which yields the marginal threshold.
The integrand of Eq.~\eqref{eq:gpk} is then singular at the resonant energies, $\Omega = m\omega_s(\mathcal{E}_m)$, which is handled by the Sokhotski--Plemelj rule as long as the rest of the integrand is regular there.
This is no longer the case if $\omega_s(\mathcal{E})$ is non-monotonic or if $\mu \leq 1$.
In these cases, parts of the SD diverge.
With a finite growth rate, $\operatorname{Im}(\Omega) < 0$, the resonant denominator no longer vanishes, and the integrand stays finite.
This not only regularizes the SD but also reveals growth-rate-dependent behavior.

\pagebreak
From Eq.~\eqref{eq:gpk} with complex $\Omega$, the real and imaginary parts of $G_{k_r k_r}$ can be separated:
\begin{align}
    & \operatorname{Re}[G_{k_r k_r}(\Omega)] = -\omega_{s0}^2 \sum_{m=1}^{\infty} m \sum_{\pm} \pm \nonumber\\
    & \quad \times \int_{0}^{\mathcal{E}_{\mathrm{max}}} \frac{\mathcal{H}_{m,k_r k_r}(\mathcal{E})\, \operatorname{Im}(\Omega)}{[\operatorname{Re}(\Omega) \mp m\omega_s(\mathcal{E})]^2 + [\operatorname{Im}(\Omega)]^2}\, d\mathcal{E}, \label{eq:gpk_real_complex}\\
    & \operatorname{Im}[G_{k_r k_r}(\Omega)] = -\omega_{s0}^2 \sum_{m=1}^{\infty} m \sum_{\pm} \pm \nonumber\\
    & \quad \times \int_{0}^{\mathcal{E}_{\mathrm{max}}} \frac{\mathcal{H}_{m,k_r k_r}(\mathcal{E})\, [\operatorname{Re}(\Omega) \mp m\omega_s(\mathcal{E})]}{[\operatorname{Re}(\Omega) \mp m\omega_s(\mathcal{E})]^2 + [\operatorname{Im}(\Omega)]^2}\, d\mathcal{E}. 
    \label{eq:gpk_imag_complex}
\end{align}
For $\operatorname{Im}(\Omega) \rightarrow 0^-$, Eqs.~\eqref{eq:gpk_real_complex} and \eqref{eq:gpk_imag_complex} reduce to Eqs.~\eqref{eq:gpk_real} and \eqref{eq:gpk_imag}.
In this section, we first explain how a finite growth rate changes the SD and then analyze the growth-rate dependence of the threshold for short bunches, for which analytical approximations exist.

\subsection{Effect on the stability diagram}
\label{sec:growth_sd}
Introducing $\operatorname{Im}(\Omega)$ changes the SD and thus the intensity threshold.
It also changes $\theta_{G,u}$, which may shift the most unstable beam harmonic $k$ and thus the coupled-bunch mode number $l = k \bmod M$.
Moreover, $\theta_G$ along the SD no longer covers the full range from $-90^\circ$ to $90^\circ$.
Consequently, not every combination of impedance slope and beam harmonic can excite an instability.
For example, $k=21\,068$ to $k=21\,070$ in Fig.~\ref{fig:apply_pc_SPS} cannot develop an instability with the given growth rate.

In the following, we treat the two cases in which parts of the SD diverge for $\operatorname{Im}(\Omega)\rightarrow0^-$: a tail form factor $\mu\leq1$ and a non-monotonic synchrotron frequency.
For each case, we identify which part of the SD diverges and how a finite growth rate regularizes it.

\subsubsection{Tail form factor $\mu\leq1$}
\begin{figure}[!htb]
    \centering
    \includegraphics[width=\columnwidth]{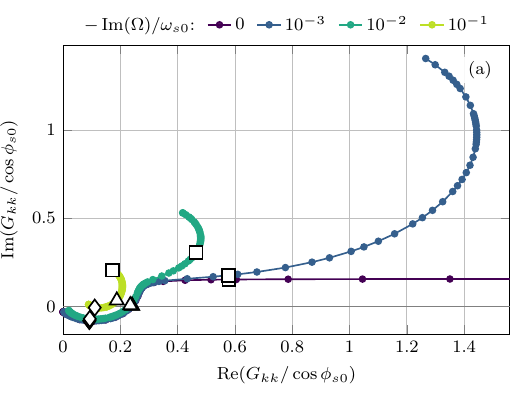}
    \includegraphics[width=\columnwidth]{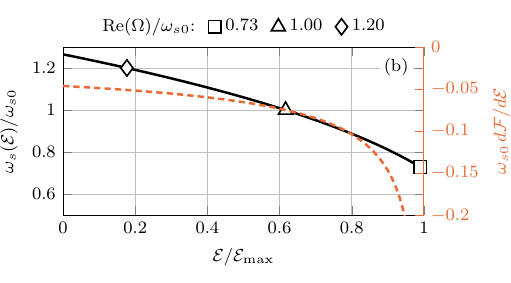}
    \caption{BSM with $r_h=2$, $r_v=0.3$, $\phi_\mathrm{max}=2.0$, $\mu=0.5$, and $k_r=15$.
    (a) SD for different growth rates $-\operatorname{Im}(\Omega)$.
    (b) $\omega_s(\mathcal{E})$ and the derivative of the distribution function, $\omega_{s0}\,d\mathcal{F}(\mathcal{E})/d\mathcal{E}$, which diverges at the bunch edge for $\mu<1$.
    The open symbols mark different locations in the synchrotron sidebands and their values in the SD.}
    \label{fig:SD_growth_rate_C_marks}
\end{figure}

Figure~\ref{fig:SD_growth_rate_C_marks} shows the effect of $\mu<1$ on the SD for $\operatorname{Im}(\Omega)\rightarrow0^-$ and $\operatorname{Im}(\Omega)<0$.
The singularity of $d\mathcal{F}/d\mathcal{E}$ leads to diverging real parts at the bunch edge and thus to a marginal threshold of zero for an arbitrary impedance.
For any $\operatorname{Im}(\Omega)<0$, the SD is fully convergent, and for very high growth rates, the impact of the singularity on the SD becomes negligible.
For $\mu=1$, the imaginary part, not the real part, diverges at the bunch edge [see the inset of Fig.~\ref{fig:SD_growth_rate_D}(a) at $\operatorname{Re}(\Omega)=\omega_s(\mathcal{E}_\mathrm{max})$], still yielding a non-zero marginal threshold.
A diverging imaginary part with a finite real part, however, would excite numerous CBI modes nearly simultaneously.
Here too, a realistic SD form is recovered for $\operatorname{Im}(\Omega)<0$.
\subsubsection{Non-monotonic synchrotron frequency}
\begin{figure}[!htb]
    \centering
    \includegraphics[width=\columnwidth]{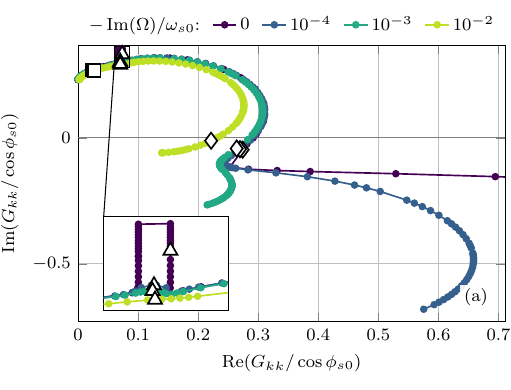}
    \includegraphics[width=\columnwidth]{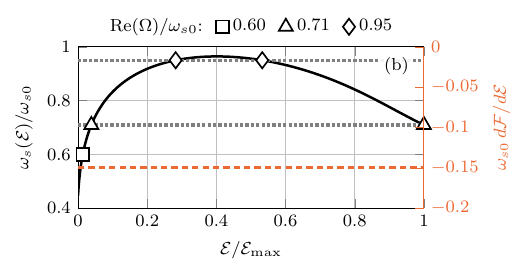}
    \caption{BLM with $r_h=4$, $r_v=0.2$, $\phi_\mathrm{max}=2.0$, $\mu=1$, and $k_r=43$.
    (a) SD for different growth rates $-\operatorname{Im}(\Omega)$; the inset enlarges the region around $\operatorname{Re}(\Omega)=\omega_s(\mathcal{E}_\mathrm{max})$.
    (b) $\omega_s(\mathcal{E})$ and the derivative of the distribution function, $\omega_{s0}\,d\mathcal{F}(\mathcal{E})/d\mathcal{E}$, which is constant for $\mu=1$.
    The open symbols mark different locations in the synchrotron sidebands and their values in the SD.
    The black dotted lines indicate frequencies at which two parts of the bunch contribute to the same $G_{k_r k_r}(\Omega)$.}
    \label{fig:SD_growth_rate_D}
\end{figure}

Calculating the SD for a beam with a non-monotonic $\omega_s$ and $\operatorname{Im}(\Omega)\rightarrow0^-$ leads to diverging real and imaginary parts of $G_{k_r k_r}$ at $d\omega_s/d\mathcal{E}=0$ and thus to a marginal threshold of zero.
In this scenario again, $\operatorname{Im}(\Omega)<0$ regularizes the SD.
Figure~\ref{fig:SD_growth_rate_D} presents the SD for a beam with non-monotonic $\omega_s(\mathcal{E})$ in combination with $\mu=1$.
For $\operatorname{Re}(\Omega)<\omega_s(\mathcal{E}_\mathrm{max})$, only one part of the bunch contributes to the real part of $G_{k_r k_r}$ (square marker).
At $\operatorname{Re}(\Omega)=\omega_s(\mathcal{E}_\mathrm{max})$, a second part of the bunch starts to contribute (triangle).
For $\mu<1$, the real part at $\operatorname{Re}(\Omega)=\omega_s(\mathcal{E}_\mathrm{max})$ would diverge.
For $\mu=1$, only the imaginary part diverges [see the inset of Fig.~\ref{fig:SD_growth_rate_D}(a)].
The real part jumps by an amount that depends on $\mathcal{H}_{m,k_r k_r}(\mathcal{E}_\mathrm{max})$.
A tail form factor $\mu>1$ suppresses the contribution from $\omega_s(\mathcal{E}_\mathrm{max})$, leading to a continuous SD at this position.

\subsection{Short bunches in double-harmonic rf systems}
\label{sec:drf_saa}
In contrast to the long bunches considered in the plots of Figs.~\ref{fig:SD_growth_rate_C_marks} and \ref{fig:SD_growth_rate_D}, the threshold of short bunches can be approximated analytically with the SAA introduced in Section~\ref{sec:saa}.
We first extend the SAA scaling factor of the marginal threshold, Eq.~\eqref{eq:scale_bsm}, to BLM and then discuss the growth-rate dependence.

A formula for CBI thresholds in BSM and BLM was presented in Ref.~\cite{Mauro}, using a Gaussian distribution.
In BLM, the higher-harmonic voltage reduces the focusing at the bunch center, and the signs of the terms with $r_v$ are reversed with respect to BSM, leading to $\phi_a = \sqrt{2\mathcal{E}/(1 - r_v r_h)}$ and
\begin{equation}
    \omega_s(\mathcal{E}) \approx \omega_{s0}\sqrt{1 - r_v r_h} \left[1 - \frac{\mathcal{E}}{8}\, \frac{1 - r_v r_h^3}{(1 - r_v r_h)^2}\right].
    \label{eq:ws_saa}
\end{equation}
By combining Eq.~\eqref{eq:srf} with the ratio of the DHRF and SHRF thresholds from Ref.~\cite{Mauro},
\begin{equation}
    \zeta_{\mathrm{th, DHRF}} = \left|1 \pm r_{v}r_{h}^3\right| \zeta_{\mathrm{th, SHRF}} \text{,}
    \label{eq:scale}
\end{equation}
an analytical approximation for the intensity threshold due to CBI for short bunches in DHRF can be obtained~\cite{IPAC26}.
The absolute value extends the formula beyond the sign change of $1 - r_v r_h^3$, up to the formation of sub-buckets at $r_v=1/r_h$, although the SAA loses accuracy in BLM as $r_v r_h$ approaches 1.

In BSM, the higher-harmonic rf system always increases the CBI threshold of short bunches.
In BLM, the threshold decreases to zero at the voltage ratio $r_{v, 0} = 1/r_{h}^{3}$, since the third-order terms of the rf voltage compensate each other there and $d\omega_s/d\mathcal{E}=0$.
Beyond this compensation point, $d\omega_s/d\mathcal{E}$ changes sign, and for $r_v > 2 r_{v, 0}$, BLM offers higher intensity thresholds than SHRF, independent of the other beam and impedance parameters.

In Ref.~\cite{Elena}, the intensity threshold with respect to the growth rate was derived for short bunches in SHRF based on the SAA and for growth rates larger than the incoherent frequency spread, $-\operatorname{Im}(\Omega)\gg\Delta \omega_s = \max[\omega_s(\mathcal{E})] - \min[\omega_s(\mathcal{E})]$.
With $-\operatorname{Im}(\Omega)\ll 2\omega_s(0)$, the non-resonant term (lower sign) in Eq.~\eqref{eq:gpk_real_complex} can be neglected, leading to $\operatorname{Re}(G_{k_r k_r}/\cos\phi_{s0}) \propto 1/[-\operatorname{Im}(\Omega)]$, independent of $\operatorname{Re}(\Omega)$.
In this linear regime, $\Delta\omega_s\ll-\operatorname{Im}(\Omega)\ll2\omega_s(0)$, the intensity threshold is therefore proportional to the growth rate.
For short bunches in SHRF, the growth rate of Ref.~\cite{Elena} yields
\begin{equation}
    \zeta_\mathrm{th, SHRF} = \frac{4\pi h^3}{M R k_r}\, \frac{-\operatorname{Im}(\Omega)}{\omega_{s0}} \text{.}
    \label{eq:growth_rate_Elena}
\end{equation}
With the SAA for DHRF [Eqs.~\eqref{eq:ws_saa_bsm} and \eqref{eq:ws_saa}], we derive the corresponding threshold in DHRF,
\begin{equation}
    \zeta_\mathrm{th, DHRF} = \sqrt{1 \pm r_v r_h}\, \zeta_\mathrm{th, SHRF} \text{.}
    \label{eq:growth_rate_relationship}
\end{equation}

\begin{figure}[!htb]
    \centering
    \includegraphics[width=\columnwidth]{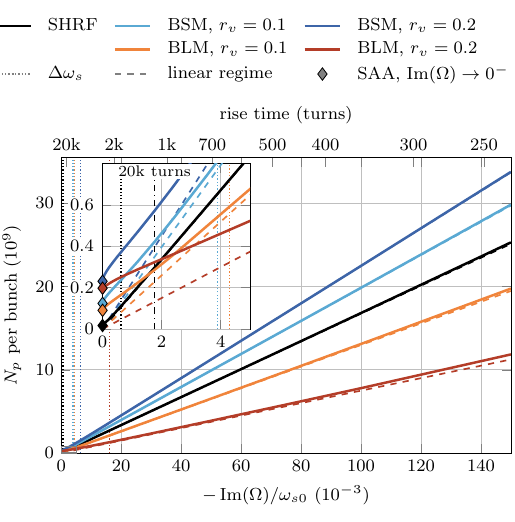}
    \caption{The growth-rate behavior of short bunches ($\phi_\mathrm{max}=0.1$, $\mu=1$, $k_r=27$) for different voltage ratios ($r_h=4$).
    Analytical predictions of Eqs.~\eqref{eq:srf} and \eqref{eq:scale} for the marginal threshold (diamonds) and of Eqs.~\eqref{eq:growth_rate_Elena} and \eqref{eq:growth_rate_relationship} for the linear regime (dashed lines) are compared with the SD method.}
    \label{fig:saa_growth_rate}
\end{figure}

Figure~\ref{fig:saa_growth_rate} illustrates different regimes depending on the growth rate.
For $\mu\geq1$, the marginal thresholds follow from Eqs.~\eqref{eq:srf} and \eqref{eq:scale}.
BLM can deliver thresholds similar to, but slightly lower than, those of BSM with the same bunch length and voltage ratio.
An advantage for BSM is expected, as the bunch length, and not the emittance, is fixed between the different cases.
As the growth rate increases from zero, the thresholds pass through a transition before they reach the linear regime, in which the DHRF threshold is $\sqrt{1 \pm r_v r_h}$ times the SHRF threshold.
This leads to far lower thresholds for BLM than for BSM and even SHRF.
An increase in the voltage ratio improves the threshold for low growth rates but flattens the curve further for BLM.
At higher growth rates, the SD thresholds increasingly deviate from the linear approximation, since the condition $-\operatorname{Im}(\Omega)\ll2\omega_s(0)$ loses its validity.
Due to the combination of large $\Delta\omega_s$ and small $\omega_s(0)$, the linear regime is small or non-existent for BLM with high voltage ratios, i.e., for $r_v r_h$ approaching 1.

\begin{figure*}[!htb]
    \centering
    \includegraphics*[width=\textwidth]{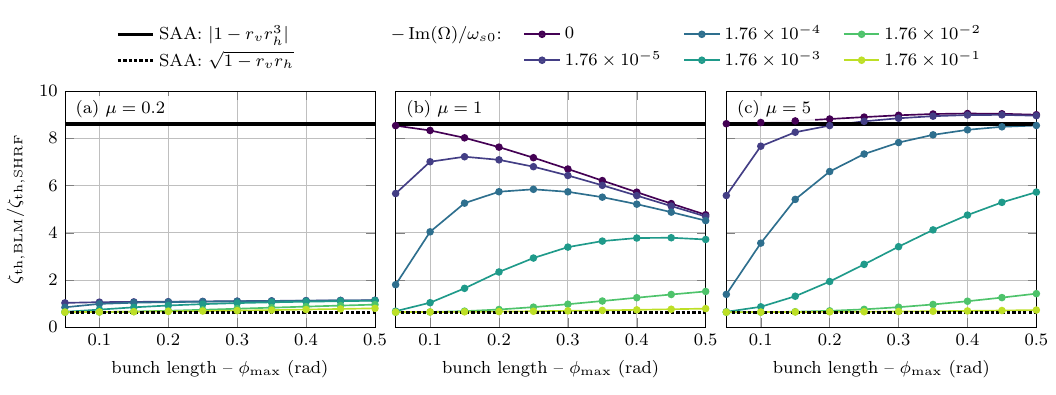}
    \caption{Intensity threshold ratio of BLM, $\zeta_\mathrm{th,BLM}/\zeta_\mathrm{th,SHRF}$, for $r_v=0.15$, $r_h=4$, $k_r=27$, and (a) $\mu=0.2$, (b) $\mu=1$, (c) $\mu=5$.
    Solid black line: SAA ratio of the marginal thresholds, $|1-r_v r_h^3|$, Eq.~\eqref{eq:scale}; dotted black line: SAA threshold ratio in the linear regime, $\sqrt{1-r_v r_h}$, Eq.~\eqref{eq:growth_rate_relationship}.}
    \label{fig:saa_growth_BLM}
\end{figure*}

Equations~\eqref{eq:scale} and \eqref{eq:growth_rate_relationship} thus provide two scaling factors between DHRF and SHRF for short bunches, each valid in one of two regimes.
In the marginal-threshold-dominated regime, the growth-rate-dependent contribution to the threshold is small compared with the marginal threshold.
The intensity threshold ratio $\zeta_\mathrm{th,DHRF}/\zeta_\mathrm{th,SHRF}$ then follows the ratio of the marginal thresholds, which approaches the SAA threshold ratio $|1\pm r_v r_h^3|$ for $\phi_\mathrm{max}\rightarrow0$ and $\mu\geq1$.
In the growth-rate-dominated (linear) regime, $\Delta\omega_s\ll-\operatorname{Im}(\Omega)\ll2\omega_s(0)$, the ratio approaches $\sqrt{1\pm r_v r_h}$ of Eq.~\eqref{eq:growth_rate_relationship}.
For sufficiently short bunches, any finite growth rate dominates, and increasing the bunch length causes a transition toward the marginal-threshold-dominated regime.
Figure~\ref{fig:saa_growth_BLM} illustrates this for BLM with $r_v=0.15$, different values of $\mu$, and different growth rates.

For $\mu<1$, the marginal threshold is zero (Section~\ref{sec:growth_sd}), so that the growth-rate-dependent contribution remains dominant [Fig.~\ref{fig:saa_growth_BLM}(a)] and the intensity threshold ratio stays close to $\sqrt{1\pm r_v r_h}$.

For longer bunches, the marginal thresholds increasingly deviate from the SAA intensity threshold factor $|1\pm r_v r_h^3|$.
While the SAA remains comparatively accurate for SHRF, it generally overestimates the DHRF thresholds.
The deviation tends to decrease with increasing $\mu$, since the threshold is then set by particles closer to the bunch center.
In BSM, $d\omega_s/d\mathcal{E}$ is still well approximated, but the Bessel functions underestimate the spectral functions $I_{mk}(\mathcal{E})$ of Eq.~\eqref{eq:Imk}.
In BLM, deviations in $d\omega_s/d\mathcal{E}$ dominate, leading to a similar discrepancy.
The competing approximation errors reverse this trend only for sufficiently high voltage ratios and large $\mu$, resulting in thresholds above the SAA prediction [Fig.~\ref{fig:saa_growth_BLM}(c)].

Beyond the validity of the SAA, the full dependence of $\omega_s(\mathcal{E})$ and $I_{mk}(\mathcal{E})$ on the DHRF potential has to be taken into account.
We therefore evaluate the SDs numerically over a wide parameter range in Section~\ref{sec:scan}.

\section{Threshold maps and stability regimes}
\label{sec:scan}
To develop a better, more intuitive understanding of the general characteristics of CBI, we calculate SDs over the parameter space given in Table~\ref{tab:great_scan}.
In the following, we focus on $r_h = 4$, since it is the most complex of the three examined harmonic ratios and exhibits all features found for $r_h = 2$ and 3.
The resonant frequency\pagebreak{} is expressed by the normalized harmonic $k_\mathrm{norm} = k_r/h = f_r/f_\mathrm{rf}$, with the rf frequency $f_\mathrm{rf} = h f_0$.
\begin{table}[!hbt]
   \caption{Parameter space of the scan for dipole instabilities (111\,600 SDs).}
   \begin{ruledtabular}
   \begin{tabular}{lccc}
       Parameter & Start & End & Step \\
       \hline
          Normalized harmonic, $k_\mathrm{norm}$ & $1/12$ & $59/12$ & $1/6$ \\
          Voltage ratio, $r_v$            & 0    & 0.25 & 0.05 \\
          Half bunch length, $\phi_\mathrm{max}$ (rad) & 0.1 & 2.0 & 0.1 \\[4pt]
          Harmonic ratio, $r_h$           & \multicolumn{3}{c}{2,\, 3,\, 4} \\
          Relative phase, $\Phi_2$ (rad)          & \multicolumn{3}{c}{0,\, $\pi$} \\
          Tail form factor, $\mu$        & \multicolumn{3}{c}{0.1,\, 0.2,\, 0.5,\, 1,\, 2,\, 5} \\
   \end{tabular}
   \end{ruledtabular}
   \label{tab:great_scan}
\end{table}

The thresholds are obtained for an arbitrary impedance with Eq.~\eqref{eq:zeta_maxre_kr}.
Since the limit $\operatorname{Im}(\Omega)\rightarrow0^-$ is unphysical and yields $\zeta_\mathrm{th}=0$ for $\mu<1$ and for a non-monotonic $\omega_s$ (Section~\ref{sec:growth_sd}), it is not helpful for a general assessment.
We choose $-\operatorname{Im}(\Omega)/\omega_{s0}=1.76\times10^{-3}$, which corresponds to a of rise time $1/[-\operatorname{Im}(\Omega)]$ of $2\times10^4$ turns for the synchrotron tune $Q_{s0}=0.0045$ (Table~\ref{tab:machines}).
All threshold maps and regimes in this section refer to this growth rate.

Interestingly, contributions from the $m>1$ terms in Eq.~\eqref{eq:gpk} have no effect on the marginal dipole threshold from Eq.~\eqref{eq:zeta_maxre_kr} as long as there is no band overlap between the relevant and higher (or lower) sidebands.
They only shift the SD upward or downward and do not contribute to $\operatorname{Re}(G_{k_r k_r}/\cos\phi_{s0})$.
For the chosen growth rate, their contribution is small but included in all SDs and thus in the thresholds shown.

\begin{figure}[!htb]
    \centering
    \includegraphics[width=\columnwidth]{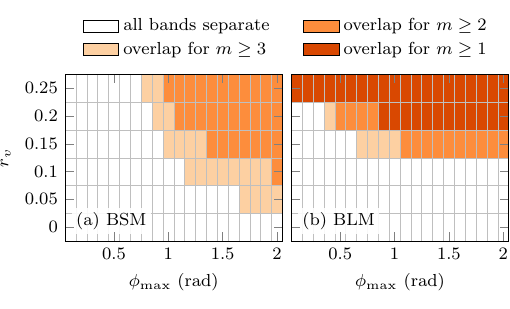}
    \caption{Overlap of the incoherent bands, $m \cdot \min[\omega_s(\mathcal{E})] \leq \Omega \leq m \cdot \max[\omega_s(\mathcal{E})]$, of adjacent azimuthal modes for (a) BSM and (b) BLM with $r_h=4$, as a function of the half bunch length $\phi_\mathrm{max}$ and the voltage ratio $r_v$.
    White: all bands separate; light to dark orange: band overlap for $m\geq3$, $m\geq2$, and $m\geq1$, i.e., for $\max(\omega_s)/\min(\omega_s)\geq4/3$, $3/2$, and $2$.
    For BLM with $r_v=1/r_h=0.25$, $\omega_s(0)=0$, so that all bands overlap for all $\phi_\mathrm{max}$.}
    \label{fig:band_overlap_n4}
\end{figure}

If, however, there is a overlap of the synchrotron sidebands, the contributions of the other $m$ have to be taken into account.
Bands $m$ and $m+1$ overlap if the ratio $\max(\omega_s)/\min(\omega_s)$ exceeds $(m+1)/m$; an overlap of bands $m$ and $m+1$ implies the overlap of all higher pairs.
Figure~\ref{fig:band_overlap_n4} indicates which bands overlap for dipole, quadrupole, and sextupole instabilities.

To assess the general dynamics, we first focus on the dipole mode before we include the impact of higher order azimuthal modes on the overall threshold.

\subsection{Dipole mode in single-harmonic rf systems}
\begin{figure}[!htb]
    \centering
    \includegraphics[width=\columnwidth]{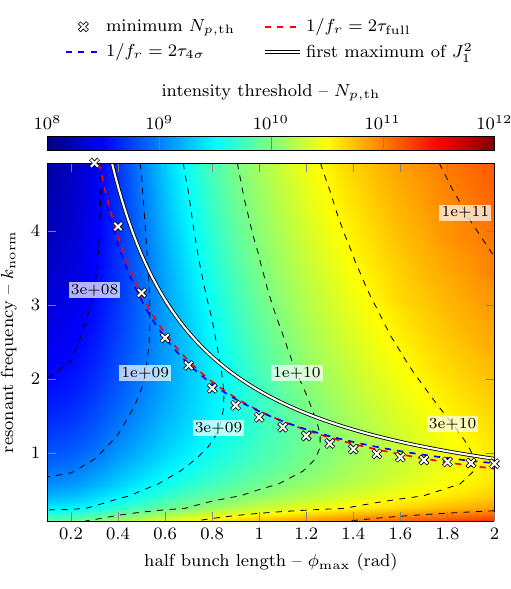}
    \caption{Intensity threshold map for an SHRF system and $\mu=1$.
    The line of minimal intensity per bunch length agrees very well with $1/f_r=2\tau_\mathrm{full}$.
    The white line marks the first maximum of $J_1^2(k_\mathrm{norm}\phi_\mathrm{max})$, $k_\mathrm{norm}\phi_\mathrm{max}=j'_{1,1}\approx1.84$.}
    \label{fig:insta_map_SRF}
\end{figure}

\begin{figure}[!htb]
    \centering
    \includegraphics[width=\columnwidth]{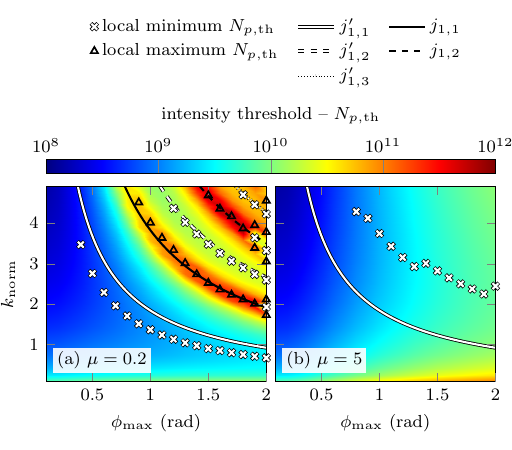}
    \caption{Intensity threshold maps for SHRF and a tail form factor of (a) $\mu=0.2$ and (b) $\mu=5$.
    Markers: local minima (white crosses) and maxima (black triangles) of $N_{p,\mathrm{th}}$ along $k_\mathrm{norm}$ for each $\phi_\mathrm{max}$.
    Lines: $k_\mathrm{norm}\phi_\mathrm{max}=j'_{1,n}$ (white, maxima of $J_1^2$) and $k_\mathrm{norm}\phi_\mathrm{max}=j_{1,n}$ (black, zeros of $J_1$) for $n=1$ (solid), $n=2$ (dashed), and $n=3$ (dotted).}
    \label{fig:insta_map_SRF_pair}
\end{figure}

Figure~\ref{fig:insta_map_SRF} presents the intensity threshold for an SHRF system with $\mu=1$.
The worst possible resonant frequency yielding the minimum threshold per $\phi_\mathrm{max}$ coincides well with $1/f_r=2\tau_\mathrm{full}$ or $1/f_r=2\tau_{4\sigma}$.
The $4\sigma$ bunch length $\tau_{4\sigma}$ can be calculated from the full width at half maximum, $\tau_\mathrm{FWHM}$, assuming a Gaussian bunch: $\tau_{4\sigma} = \sqrt{2/\ln 2}\,\tau_\mathrm{FWHM}$.
If $\mu$ is decreased, the effective bunch length is increased.
Thus, the line of minimum $N_{p,\mathrm{th}}$ moves down, and the threshold values generally increase.
The effect is reversed for $\mu>1$.

For $\mu\geq1$ and SHRF, the main lobe of the spectral function $I_{mk}$ always defines the threshold.
Neither the derivative of the distribution function, $d\mathcal{F}/d\mathcal{E}$, nor that of the synchrotron frequency, $d\omega_s/d\mathcal{E}$, is strong enough to push the instability to the outer parts of the bunch.

The singularity of $d\mathcal{F}/d\mathcal{E}$ for $\mu<1$, however, activates the side lobes, leading to local maxima and minima depending on the combination of $k_\mathrm{norm}$ and $\phi_\mathrm{max}$ [Fig.~\ref{fig:insta_map_SRF_pair}(a)].
This singularity sits at the bunch edge.
With increasing $k_\mathrm{norm}$, the spectral function at this edge alternates between zeros and lobe maxima.
A zero at the edge ($k_\mathrm{norm}\phi_\mathrm{max}=j_{1,n}$) suppresses the singularity and gives a local maximum of the threshold.
The maximum of a side lobe at the edge ($k_\mathrm{norm}\phi_\mathrm{max}\approx j'_{1,n}$, $n\geq2$) enhances the singularity and gives a local minimum.
The Bessel approximation of the spectral function may not be accurate in its absolute value for longer bunches and higher $k_\mathrm{norm}$, but it still locates these extrema well.

For $\mu>1$, the threshold minima are pushed off the predicted minima but are still defined by the main lobe [Fig.~\ref{fig:insta_map_SRF_pair}(b)].
\subsection{Dipole mode in double-harmonic rf systems}

\begin{figure}[!htb]
    \centering
    \includegraphics*[width=\columnwidth]{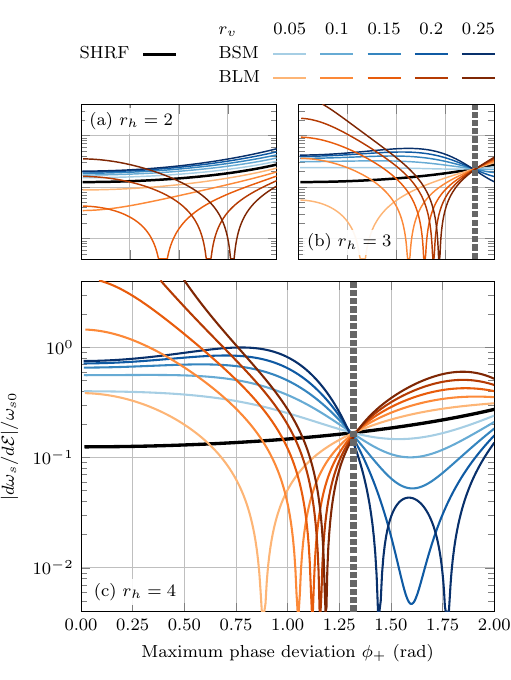}
    \caption{Absolute normalized derivative of the synchrotron frequency, $|d\omega_s/d\mathcal{E}|$, as a function of the maximum phase deviation $\phi_{+}$ for SHRF (black), BSM (blue), and BLM (orange) with $\phi_\mathrm{max}=2$ and voltage ratios $r_v=0.05$ to $0.25$ (darker for larger $r_v$).
    (a) $r_h=2$, (b) $r_h=3$, (c) $r_h=4$; all panels have the same axes.
    The gray dotted lines mark the phase deviation at which the BSM and BLM curves cross the SHRF curve ($\phi_{+} \approx 1.32$ for $r_h=4$, $1.81$ for $r_h=3$, none for $r_h=2$).}
    \label{fig:abs_domega_s_phi2_vs_phi_panels}
\end{figure}

The introduction of a higher-harmonic rf system changes the shape of the potential well, with two consequences.
First, the potential well itself enters the spectral functions in Eq.~\eqref{eq:Imk}.
Second, it modifies $\omega_s(\mathcal{E})$.
We start with the impact on $\omega_s(\mathcal{E})$.
The instability threshold is not defined by the overall synchrotron frequency spread $\Delta\omega_s$ but by the local derivative of $\omega_s$ at the position of the instability or, more accurately, by the local spread of $\omega_s$ in the vicinity of the instability.
This is consistent with observations: in the CERN SPS, the fourth-harmonic rf system in BLM degraded the beam stability, even with a synchrotron frequency spread five times larger than in an SHRF system~\cite{Bohl1998,Shaposhnikova2005}.
Therefore, it is helpful to inspect $d\omega_s/d\mathcal{E}$ along the bunch, as shown in Fig.~\ref{fig:abs_domega_s_phi2_vs_phi_panels}.
For $r_h=4$, the important points are the intersections of the DHRF derivatives with the SHRF derivative: one for BSM and two for BLM.
The first intersection exists only for BLM and depends on the voltage ratio.
The second intersection of BLM and the only one of BSM coincide, and they are only slightly affected by the voltage ratio.
The intersection is located at $\phi_{+}\approx1.32$ and is marked with a gray dotted line.
For $r_h=3$, the dynamics are essentially the same, with the intersections located at larger amplitudes and the common intersection at $\phi_{+}\approx1.8$.
For $r_h=2$, there is no common intersection and only one BLM intersection for $r_v \leq 0.15$.

\begin{figure}[!htb]
    \centering
    \includegraphics[width=\columnwidth]{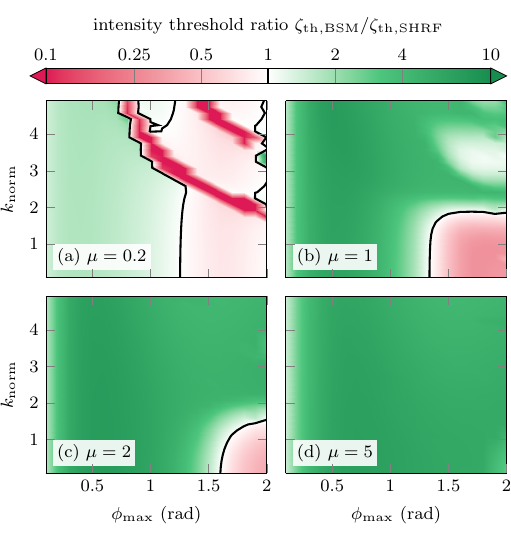}
    \caption{Ratio of the intensity thresholds of BSM and SHRF, $\zeta_\mathrm{th,BSM}/\zeta_\mathrm{th,SHRF}$, for $r_h=4$, $r_v=0.15$, and (a) $\mu=0.2$, (b) $\mu=1$, (c) $\mu=2$, (d) $\mu=5$.
    Green: BSM has a higher threshold than SHRF; red: a lower one.
    The black lines mark a ratio of 1.}
    \label{fig:ratio_rescc_BSM_n4_rv0p15}
\end{figure}

\begin{figure}[!htb]
    \centering
    \includegraphics[width=\columnwidth]{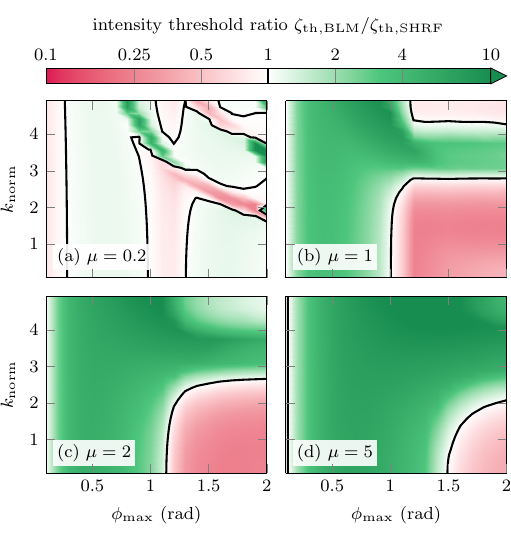}
    \caption{Ratio of the intensity thresholds of BLM and SHRF, $\zeta_\mathrm{th,BLM}/\zeta_\mathrm{th,SHRF}$, for $r_h=4$, $r_v=0.15$, and (a) $\mu=0.2$, (b) $\mu=1$, (c) $\mu=2$, (d) $\mu=5$.
    Green: BLM has a higher threshold than SHRF; red: a lower one.
    The black lines mark a ratio of 1.}
    \label{fig:ratio_rescc_BLM_n4_rv0p15}
\end{figure}

To evaluate the impact of the intersections on the threshold maps, we plot the ratio of the threshold of a given DHRF setting to that of SHRF, which gives the relative gain or loss directly (Figs.~\ref{fig:ratio_rescc_BSM_n4_rv0p15} and \ref{fig:ratio_rescc_BLM_n4_rv0p15}), instead of the absolute thresholds as in Fig.~\ref{fig:insta_map_SRF}.
To isolate the effect of the changes of $d\omega_s/d\mathcal{E}$, we focus on low $k_\mathrm{norm}$, below the $j'_{1,1}$ line.

For BSM (Fig.~\ref{fig:ratio_rescc_BSM_n4_rv0p15}), the intersection point at $\phi_\mathrm{max}\approx1.3$ coincides with a sharp drop of the relative intensity threshold gain for $\mu\leq1$.
BSM has a larger local spread than SHRF at every bunch position if $\phi_\mathrm{max}<1.3$, so the threshold is higher in this region for any $\mu$.
A tail form factor $\mu\leq1$ pulls the instability to the edge of the bunch.
For $\phi_\mathrm{max}>1.3$, the local spread is reduced there, and the threshold drops strongly.
A tail form factor $\mu>1$ can partially compensate for the effect of the reduced spread at the bunch edge by putting more weight on the bunch center.
The region of reduced intensity threshold shrinks for larger $\mu$ or disappears entirely.

For BLM (Fig.~\ref{fig:ratio_rescc_BLM_n4_rv0p15}), short bunches in the SAA range can have a lower threshold than in SHRF due to the non-zero growth rate (compare Fig.~\ref{fig:saa_growth_BLM}).
Further, $\mu<1$ directly reveals the different regions of the derivatives.
A sufficiently high $\mu$ can push the instability into the region of increased spread, but the gain regions are smaller than for BSM.
However, the general dynamics of the two cases are very similar.

The impact of the changed potential on the spectral functions is less straightforward.
In general, the behavior of DHRF is hard to predict in the upper-right part of the parameter space, i.e., for long bunches and high $k_\mathrm{norm}$.
Beyond the first maximum of $J_1^2$, local maxima and minima of the threshold alternate rapidly.
In DHRF, the modified $d\omega_s/d\mathcal{E}$ and the choice of $\mu$ can either counteract or enhance the slope of the spectral function, which leads to large swings between gains and losses compared with SHRF.

In summary, the largest gains in the dipole-mode threshold with DHRF are achieved for large $\mu$.
Around and below the first maximum of $J_1^2$, the gains and losses are determined by the change of $d\omega_s/d\mathcal{E}$.

\subsection{Higher azimuthal modes}
\begin{figure*}[!htb]
    \centering
    \includegraphics*[width=\textwidth]{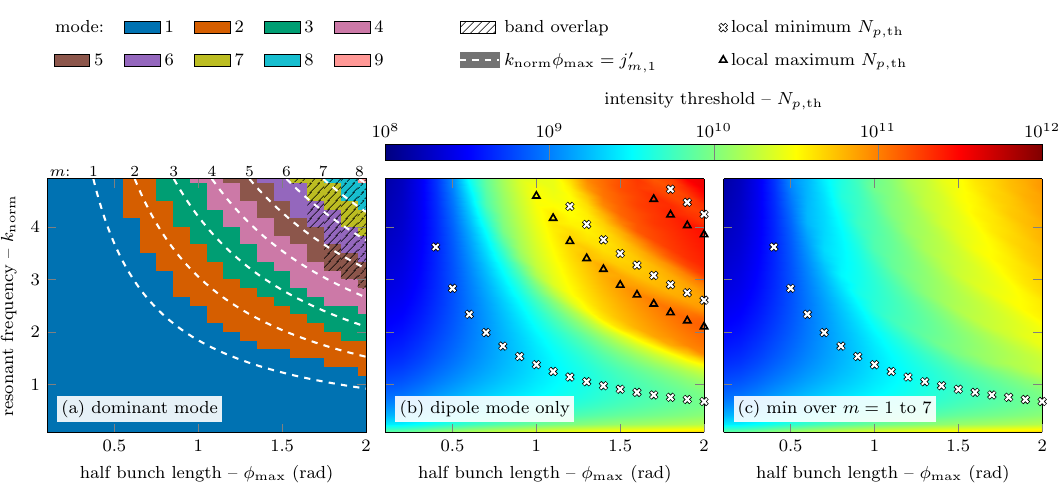}
    \caption{Higher azimuthal modes for SHRF with $\mu=0.5$.
    (a) Dominant azimuthal mode at the lowest threshold of all bands; hatched: band overlap.
    White dashed lines: first maxima of $J_m^2$, $k_\mathrm{norm}\phi_\mathrm{max}=j'_{m,1}$.
    (b) Intensity threshold of the dipole mode only and (c) for $m=1$ to $7$; markers: local minima (white crosses) and maxima (black triangles) of $N_{p,\mathrm{th}}$ along $k_\mathrm{norm}$ for each $\phi_\mathrm{max}$.}
    \label{fig:dominant_m_SRF_mu05}
\end{figure*}
\begin{figure}[!htb]
    \centering
    \includegraphics[width=\columnwidth]{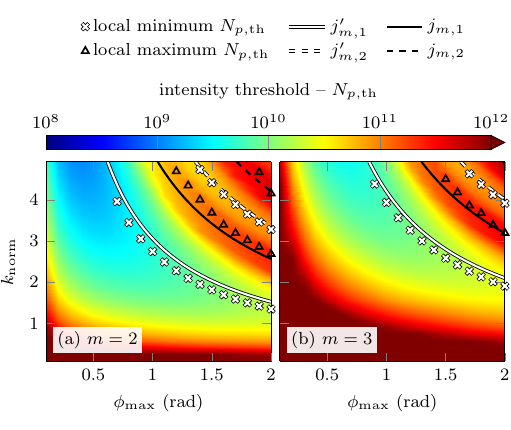}
    \caption{Intensity threshold maps with SHRF and $\mu=0.5$ for (a) the quadrupolar ($m=2$) and (b) the sextupolar ($m=3$) instability.
    Markers: local minima (white crosses) and maxima (black triangles) of $N_{p,\mathrm{th}}$ along $k_\mathrm{norm}$ for each $\phi_\mathrm{max}$.
    Lines: $k_\mathrm{norm}\phi_\mathrm{max}=j'_{m,n}$ (white, maxima of $J_m^2$) and $k_\mathrm{norm}\phi_\mathrm{max}=j_{m,n}$ (black, zeros of $J_m$) for $n=1$ (solid) and $n=2$ (dashed).}
    \label{fig:insta_map_SRF_m23}
\end{figure}

For binomial distributions with $\mu>1$ and SHRF, the dipole mode always has the lowest threshold~\cite{IvanFCC, Karpov2024}.
This is not the case for distributions that put more weight on the outer part of the bunch.
For $\mu=0.5$, the threshold maps of the quadrupole mode [$m=2$, Fig.~\ref{fig:insta_map_SRF_m23}(a)] and the sextupole mode [$m=3$, Fig.~\ref{fig:insta_map_SRF_m23}(b)] have the same structure as that of the dipole mode, with the extrema now set by $J_m$.
Since the extrema of the Bessel functions $J_m$ are located at different positions for different orders, the overall instability threshold is handed over between the modes.
As the Bessel functions approximate the spectral functions, the first maxima of $J_m^2$, $k_\mathrm{norm}\phi_\mathrm{max} = j'_{m,1}$, predict the dominant mode very well [Fig.~\ref{fig:dominant_m_SRF_mu05}(a)].
Taking the higher order azimuthal modes into account makes the intensity thresholds considerably lower and the whole map smoother [Fig.~\ref{fig:dominant_m_SRF_mu05}(c)], since the thresholds are then given by the envelope of the spectral functions of all modes rather than by the spectral function of the dipole mode.

\begin{figure}[!htb]
    \centering
    \includegraphics[width=\columnwidth]{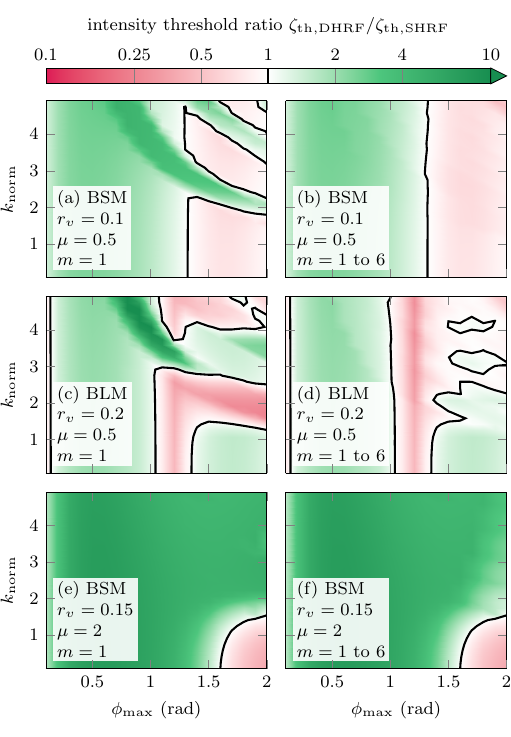}
    \caption{Ratio of the intensity thresholds of DHRF and SHRF, $\zeta_\mathrm{th,DHRF}/\zeta_\mathrm{th,SHRF}$, for $r_h=4$.
    Left: dipole mode only; right: $m=1$ to $6$ combined.
    Green: DHRF has a higher threshold than SHRF; red: a lower one.
    The black lines mark a ratio of 1.}
    \label{fig:ratio_bands_mu0p5}
\end{figure}

For DHRF, higher azimuthal modes can have the lowest threshold even for $\mu>1$, as the modified $d\omega_s/d\mathcal{E}$ can shift the instability to the bunch edge.
Consequently, the potential gains or losses due to DHRF are significantly altered when higher azimuthal modes are taken into account.
For the dipole mode alone, the ratio of DHRF to SHRF in the area above $k_\mathrm{norm}\phi_\mathrm{max}=j_{1,1}$ is hard to predict and characterized by fast changes between large gains and losses.
With the higher azimuthal modes, the ratio varies less and stays closer to 1 (Fig.~\ref{fig:ratio_bands_mu0p5}), with the largest change for $\mu<1$.

As for the dipole mode, the intersection of $|d\omega_s/d\mathcal{E}|$ of DHRF and SHRF at $\phi_{+} \approx 1.32$ (Fig.~\ref{fig:abs_domega_s_phi2_vs_phi_panels}) may also decide whether DHRF gains or loses near the extrema of the higher-order Bessel functions, since the resonant part of the bunch moves outward with increasing $m$.

\subsection{Stability regimes of double-harmonic rf systems}
\begin{figure}[!htb]
    \centering
    \includegraphics[width=\columnwidth]{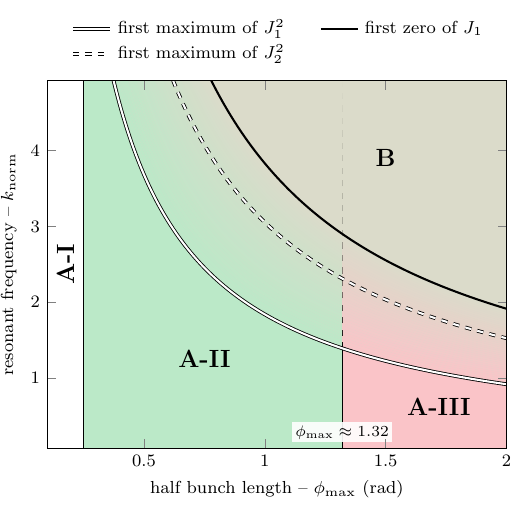}
    \caption{Schematic of the different DHRF regimes for BSM with $r_h=4$.
    The regimes A and B are separated by a transition regime given by the extrema of the Bessel functions.
    Regime A is subdivided into A-I, described by the SAA, and A-II and A-III, below and above the intersection of $|d\omega_s/d\mathcal{E}|$ of DHRF and SHRF at $\phi_\mathrm{max}\approx1.32$ (Fig.~\ref{fig:abs_domega_s_phi2_vs_phi_panels}).
    Colors indicate the typical ratio $\zeta_\mathrm{th,BSM}/\zeta_\mathrm{th,SHRF}$ of the regime.}
    \label{fig:insta_map_regimes_BSM}
\end{figure}

Taking all this into account, we define general regimes for the application of DHRF, shown in Fig.~\ref{fig:insta_map_regimes_BSM}.
Regime A is dominated by the dipole mode and regime B by the higher azimuthal modes.
They are separated by a transition regime.
The dipole regime can be divided into subregimes.
A-I is well described by the SAA for short bunches.
This regime and beams with a singularity in Eq.~\eqref{eq:gpk_real} are the most sensitive to the growth rate.
In the scan, a rise time of $2\times10^4$ turns is already enough to pull the ratio below 1 [compare Fig.~\ref{fig:ratio_rescc_BLM_n4_rv0p15}(a)].
The remaining subregimes of A are determined by $|d\omega_s/d\mathcal{E}|$ (Fig.~\ref{fig:abs_domega_s_phi2_vs_phi_panels}) and $\mu$: the intersections of $|d\omega_s/d\mathcal{E}|$ with the SHRF curve decide which subregimes exist, while $\mu$ sets their limits.
For $\mu\leq1$, which pulls the instability to the bunch edge, the limits coincide with the intersection points; for $\mu>1$, more weight lies on the bunch center, and the limits shift to longer bunches.
Consequently, there is only the A-II subregime for BSM with $r_h=2$, but A-II, A-III, and A-IV for BLM with $r_h=4$.
Regime B is still difficult to predict, but it is usually characterized by losses for $\mu<1$ and gains for $\mu>1$ (Fig.~\ref{fig:ratio_bands_mu0p5}); in addition, the intersection points of $|d\omega_s/d\mathcal{E}|$, which also define the subregimes of A, may still affect it.

\section{Macroparticle simulation}
\label{sec:sim}
In this section, we verify the SD method and the growth-rate behavior of Section~\ref{sec:growth} in an independent, controllable, and reproducible environment.
For this purpose, we simulate the beam with the macroparticle code BLonD~\cite{Blond}.
The simulations are performed with the scaled model from Table~\ref{tab:machines}.
Before the comparison, we start with some general remarks regarding the characteristics of CBI.
\subsection{Unstable beam spectrum}
\begin{figure}[!htb]
    \centering
    \includegraphics[width=\columnwidth]{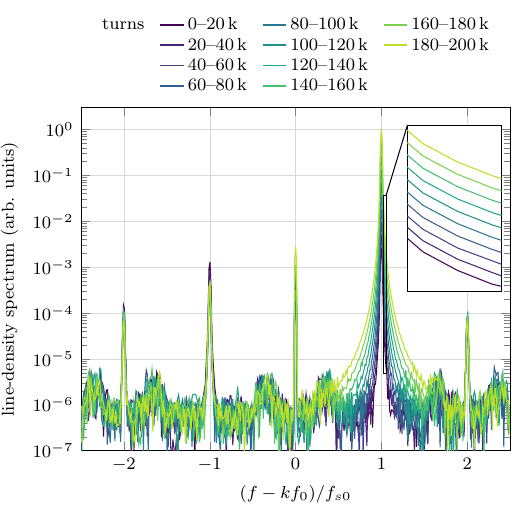}
    \caption{Development of an instability in the dipole sideband of the beam harmonic $k_\mathrm{nb}=27$ for SHRF, $\phi_\mathrm{max}=0.1$, $\mu=1$, $N_p=2\times10^{8}$ in the scaled model ($R=1$~M$\Omega$, $Q=50$, $f_r=k_\mathrm{nb}f_0$): Fourier transform (Hann window) of the line-density perturbation for different parts of the simulation.
    The parallel flanks in the inset show the same line shape in all segments.}
    \label{fig:profile_sideband_SRF_2e8}
\end{figure}

For a given intensity, solving the Lebedev equation yields one distinct unstable solution $\Omega_u$.
For $\operatorname{Im}(\Omega_u)\rightarrow0^-$, the instability takes an infinite number of turns to develop.
The resonance condition $\omega_s(\mathcal{E})=\operatorname{Re}(\Omega_u)$ is then fulfilled only by an infinitesimally small part of the bunch, and the unstable mode approaches a single van Kampen mode.
In the frequency domain, a single sharp line at $\operatorname{Re}(\Omega_u)$ grows inside the incoherent band.
With a finite growth rate, this line acquires a finite width.
Since the unstable perturbation evolves as $e^{i\Omega_u t}$, i.e., grows as $e^{-\operatorname{Im}(\Omega_u) t}$, its spectrum is the convolution of the lines at $\operatorname{Re}(\Omega_u)$ around the beam harmonics with a Lorentzian whose width is set by $\operatorname{Im}(\Omega_u)$.
As the instability grows, the amplitude at $\operatorname{Re}(\Omega_u)$ increases exponentially, whereas the line shape stays the same, since it is defined by $\operatorname{Im}(\Omega_u)$ alone, as shown in Fig.~\ref{fig:profile_sideband_SRF_2e8}.
With larger growth rates, the bandwidth of the unstable mode increases.
The mode is broader in phase space and affects more particles.
This can also be seen in the SDs, as the growth rate shrinks the range of $\theta_G$ covered by the SD (Section~\ref{sec:growth_sd}).

\subsection{Comparison with BLonD}
Simulations are a versatile cross-check, but the range of observable growth rates is limited.
For very small growth rates, simulations have to be exceedingly long.
Additionally, the beginning of the instability is set by the random starting condition (seed), which might prolong the excitation.
Large growth rates lead to a fast change of the starting conditions, leaving only a small time window for evaluation.
In addition, the mode evolution saturates, and the phase-space perturbation is then no longer described by the linearized theory.

To evaluate the growth rate from the simulations, we calculate the centroid perturbation and then filter around the coupled-bunch mode.
This prolongs the available window, as, at the beginning and end of the instability evolution, other modes might still be active or start to emerge.
In the time domain, the evaluation window starts when the centroid oscillation surpasses a minimum displacement and ends before it saturates.
Other approaches, based directly on the line density, on a singular value decomposition, or on the shape of the spectral line, yield very similar results.
\begin{figure}[!htb]
    \centering
    \includegraphics[width=\columnwidth]{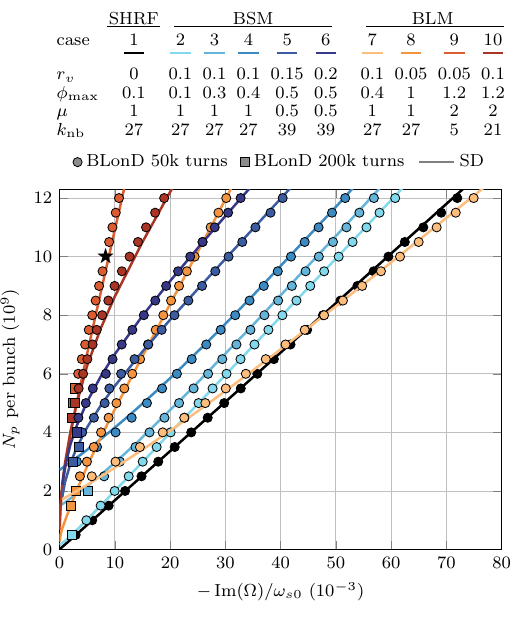}
    \caption{Growth rate versus bunch intensity from BLonD simulations (markers) and from the SD method (solid lines) in the scaled model with $r_h=4$ for SHRF, BSM, and BLM.
    Resonator $R=1$~M$\Omega$, $Q=50$.
    The star marks the run shown in Fig.~\ref{fig:phase_space_perturbation_turns_1e10}.}
    \label{fig:growth_rate_blond_vs_cbifsd}
\end{figure}
\begin{figure*}[!tb]
    \centering
    \includegraphics*[width=\textwidth]{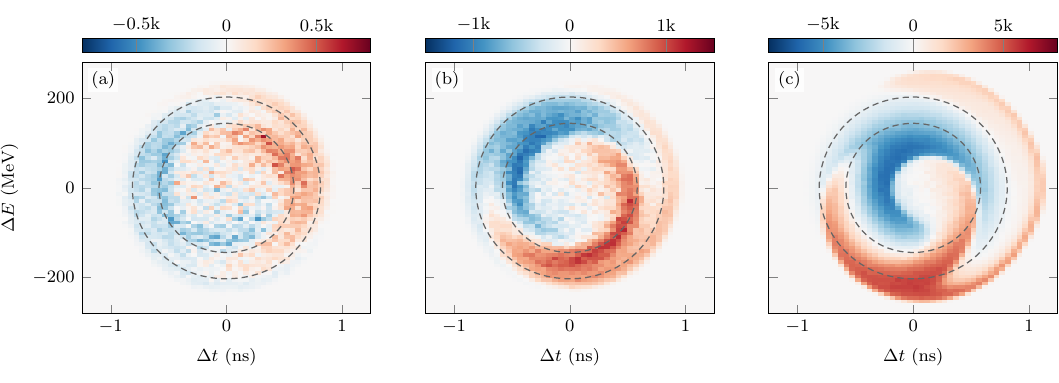}
    \caption{Evolution of the phase-space perturbation of one bunch in the BLonD simulation marked by the star in Fig.~\ref{fig:growth_rate_blond_vs_cbifsd} (case 9: BLM, $r_v=0.05$, $\phi_\mathrm{max}=1.2$, $\mu=2$, $k_\mathrm{nb}=5$, $N_p=10^{10}$): macroparticle counts per bin minus the counts at turn 0 at (a) turn $2.8\times10^4$, (b) turn $3.3\times10^4$, (c) turn $4.2\times10^4$.
    Each panel has its own symmetric color scale.
    Dashed circles: unstable trajectories, $\omega_s(\mathcal{E})=\operatorname{Re}(\Omega_u)$, of the SD calculation for the simulated intensity.}
    \label{fig:phase_space_perturbation_turns_1e10}
\end{figure*}

Figure~\ref{fig:growth_rate_blond_vs_cbifsd} compares BLonD simulations and SD predictions for different beams and rf settings over a large intensity range.
The two methods agree very well over the whole intensity and growth-rate ranges.
Cases 1 to 7 come from simulations with short bunches in SHRF, BSM, and BLM.
The remaining three, cases 8 to 10, are long bunches in BLM with a non-monotonic $\omega_s$.
For the short bunches, some of the characteristics discussed in Section~\ref{sec:drf_saa} are visible again.
Cases 1 and 2 differ only in $r_v$ and therefore have different slopes of the growth rate.
As the bunch length is increased from case 2 to case 4, the synchrotron frequency spread increases, so the linear regime is reached for each case at a higher growth rate.
Cases 5 and 6 are BSM bunches with $\mu=0.5$ and $k_\mathrm{nb}=39$.
Since the real part of the SD diverges at the bunch edge for $\mu<1$ and $\operatorname{Im}(\Omega)\rightarrow0^-$ (Section~\ref{sec:growth_sd}), their thresholds fall steeply as the growth rate decreases.
Case 7 is the BLM counterpart of case 4, with the same $\phi_\mathrm{max}$, $r_v$, $\mu$, and $k_\mathrm{nb}$.
Its threshold is lower and rises more slowly with the growth rate, in line with the trend of Eqs.~\eqref{eq:scale} and \eqref{eq:growth_rate_relationship}.
Cases 8 to 10 have very low thresholds for low growth rates, as the singularity of the non-monotonic $\omega_s$ reduces the threshold (Section~\ref{sec:growth_sd}).
The phase-space perturbation of the simulation of case 9 marked by the star is shown in Fig.~\ref{fig:phase_space_perturbation_turns_1e10}.
The SD predicts the instability to exist simultaneously at two different positions, marked with the dashed circles.
In Fig.~\ref{fig:phase_space_perturbation_turns_1e10}(a), the mode slowly emerges from the noise at the two predicted positions.
The mode is clearest in (b).
Both rings are visible, and in each ring the bandwidth of the instability spreads the perturbation over a broader band, covering a range of synchrotron frequencies, which slightly smears the rings.
The resulting crescents are tilted differently because $d\omega_s/d\mathcal{E}$ has opposite signs at the two rings.
In (c), the perturbation has grown beyond the validity of the linearized theory.

\section{Measurements at the CERN SPS}
\label{sec:meas}
The SPS 200~MHz traveling-wave cavities~\cite{Dome1976, Coupard2014} have multiple HOMs~\cite{SPSimpedance, Kraemer2020}.
A particularly strong one at about 914~MHz, already considered in Fig.~\ref{fig:apply_pc_SPS}, limits the beam stability~\cite{Elena, Karpov2024}.
We therefore choose it to validate the predictions of the SD method experimentally.
We approximate the SPS impedance model~\cite{Repond2019} by a single resonator with $f_r=914$~MHz, $R=1.7$~M$\Omega$, and $Q=3000$.
We first describe the setup and the beam, then analyze the oscillations of single bunches, combine several measurements for BSM and BLM, and finally test the predicted threshold drop for long bunches in BLM.

\subsection{Rf system and beam}
The measurements were performed at flat top (Table~\ref{tab:machines}) with an rf voltage of $V_0=7.4$~MV.\looseness=-1{}
The voltage ratio was varied by adiabatically changing the voltage of the 800~MHz cavities~\cite{Boussard1979, Bohl1998} from BSM with $r_v=0.12$ to the target ratio over 100~ms.
For BLM, the phase of the 800~MHz voltage wave was adjusted as well.
In addition, the bunch length can be changed with the controlled longitudinal emittance blow-up~\cite{Tueckmantel2004, Papotti2023}.
Bandwidth noise is fed into the beam phase loop of the 200~MHz rf system around transition crossing and at the end of the acceleration ramp.
The noise covers only the synchrotron frequency range of the bunch center, so that only this part of the bunch is blown up and losses are kept to a minimum.

The measured beam is a high-intensity variant of the beam for the fixed-target physics program at the SPS~\cite{Huschauer2017}.
It has a bunch spacing of 5~ns and a non-uniform filling with $M\approx3950$ bunches on average.
The beam comprises two injections from the Proton Synchrotron, separated by gaps of roughly 1 and 1.6~\textmu s.
Each injection consists of five batches with a spacing of 0.1~\textmu s.
We exclude the first and last 5\% of the bunches of each batch from the analysis, since their stable fixed point is shifted due to beam loading.
The bunches within one measurement have a comparatively large spread in intensity, tail form factor, and bunch length.

\subsection{Analysis procedure}
The line density was measured with a wall-current monitor and recorded with an oscilloscope for one complete turn every 20 turns over a total duration of 230~ms.
The bunch intensity is obtained from the integral of the line density of each bunch, scaled to the total beam intensity, and the bunch length $\tau_\mathrm{FWHM}$ directly from the line density.
The tail form factors $\mu$ are obtained by fitting analytical line density functions to the measured ones.
At high intensity, the bunches exhibit small oscillations that are not unstable but make the fit difficult.
For this reason, the values of $\mu$ for the different emittance blow-up settings were determined from measurements with lower intensities.
The observed values of $\mu$ were $1\pm0.5$.

\begin{figure}[!htb]
    \centering
    \includegraphics[width=\columnwidth]{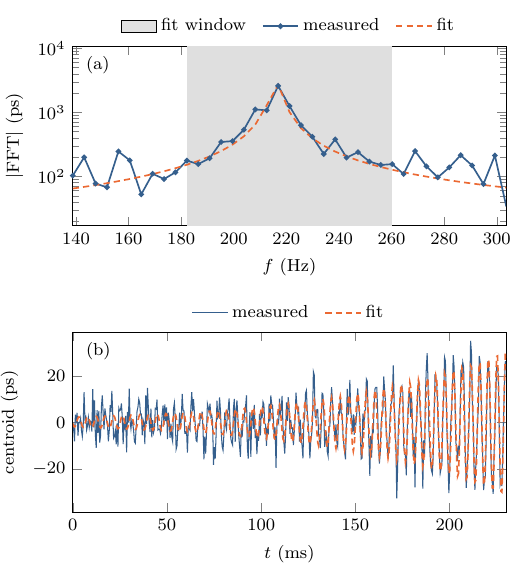}
    \caption{Unstable dipole oscillation of one bunch in SHRF ($N_p=8.1\times10^{9}$, $\tau_\mathrm{FWHM}=0.69$~ns).
    The fit is done in the frequency domain inside the gray window around the peak in the synchrotron spectrum with $A\,e^{-\operatorname{Im}(\Omega)t}\sin(2\pi ft+\varphi)$ and gives $f=216.2$~Hz and $-\operatorname{Im}(\Omega)=11.8$~s$^{-1}$.
    (a) Frequency domain, (b) time domain.}
    \label{fig:fd_fit_MD_118_bunch3451}
\end{figure}

\begin{figure*}[!htb]
    \centering
    \includegraphics*[width=\textwidth]{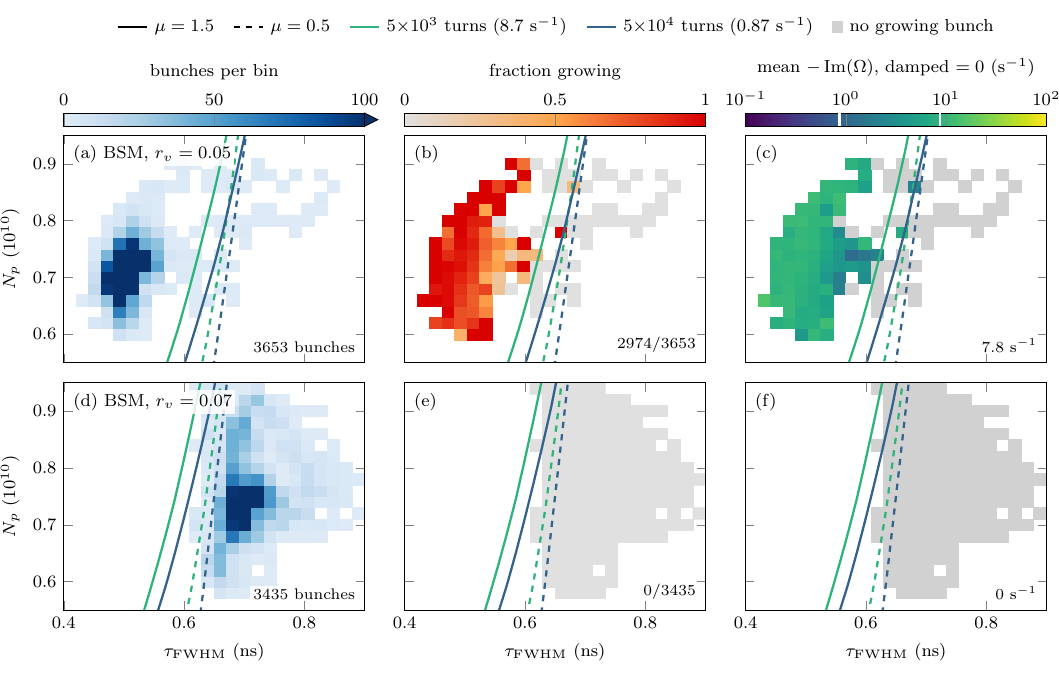}
    \caption{Oscillation behavior of all bunches of two measurements in BSM, (a)--(c) $r_v=0.05$ and (d)--(f) $r_v=0.07$.
    Only the bunches in the central 90\% of each batch are included; each bunch is sorted into bins according to its bunch length $\tau_\mathrm{FWHM}$ and intensity.
    (a), (d) Number of bunches per bin; (b), (e) fraction of growing bunches per bin, with the overall fraction in the corner; (c), (f) mean growth rate per bin, with damped and non-oscillating bunches counted as $\operatorname{Im}(\Omega)=0$, and its mean over all bunches in the corner.
    Lines: thresholds from the SD method; their color marks the growth rate on the growth-rate color bar (white marks).}
    \label{fig:MD_single_MD148_MD131}
\end{figure*}

We monitor the centroid evolution of each bunch and transform it individually into the frequency domain.
There, we fit the spectrum of an exponentially growing oscillation, $A\,e^{-\operatorname{Im}(\Omega)t}\sin(2\pi ft+\varphi)$, to the most prominent peak in the synchrotron sideband.
The signal-to-noise ratio and the relative rms deviation between the back-transformed fit and the original time-domain signal decide whether a bunch is classified as oscillating or not.
In addition, unstable and damped bunches can be distinguished by the progression of their phase.
Figure~\ref{fig:fd_fit_MD_118_bunch3451} gives an example of the fit in the frequency domain and the corresponding signals in the time domain for a growing oscillation.

Applying this method to all bunches of one measurement, we obtain the oscillation behavior over the parameter spread of the bunches, shown in Fig.~\ref{fig:MD_single_MD148_MD131}.
The figure contains three maps per measurement, all of which need to be taken into account.
Since we analyze individual bunches, even though CBI is a multi-bunch phenomenon, we need to keep in mind where the majority of the bunches is located relative to the threshold curves [Figs.~\ref{fig:MD_single_MD148_MD131}(a) and \ref{fig:MD_single_MD148_MD131}(d)].
The density map is supplemented by a map of the fraction of bunches per bin with unstable oscillations, $\operatorname{Im}(\Omega)<0$ [Figs.~\ref{fig:MD_single_MD148_MD131}(b) and \ref{fig:MD_single_MD148_MD131}(e)].
The last map displays the mean fitted growth rate per bin, with damped and non-oscillating bunches counted as $\operatorname{Im}(\Omega)=0$ [Figs.~\ref{fig:MD_single_MD148_MD131}(c) and \ref{fig:MD_single_MD148_MD131}(f)].
Both measurements agree well with the predicted behavior.
The bunches of the top measurement, in BSM with $r_v=0.05$, are located mainly in the unstable region.
Consequently, a large fraction of them are unstable, while the bunches in the transition region and in the stable region are predominantly stable.
The fitted growth rates of the unstable bunches agree well with the predictions.

The bunches of the second measurement, with $r_v=0.07$, are on average longer and lie in the stable region.
No unstable oscillations were observed.

\subsection{Combined measurements in BSM and BLM}
\begin{figure*}[!htb]
    \centering
    \includegraphics*[width=\textwidth]{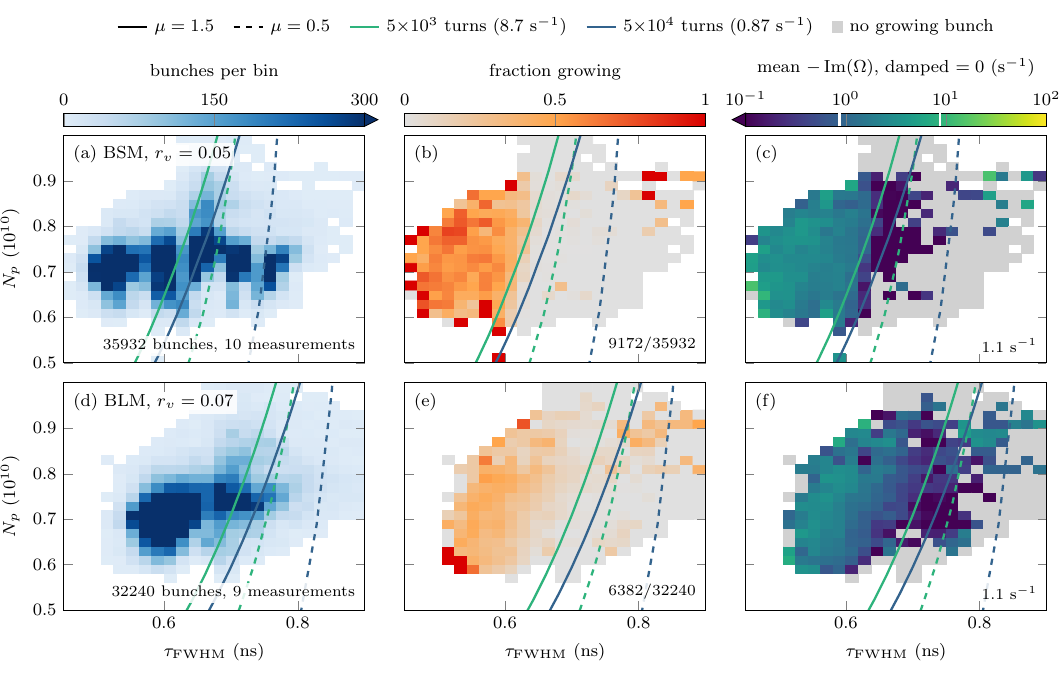}
    \caption{Oscillation behavior of all bunches of all measurements in (a)--(c) BSM with $r_v=0.05$ (ten measurements) and (d)--(f) BLM with $r_v=0.07$ (nine measurements).
    Only the bunches in the central 90\% of each batch are included; each bunch is sorted into bins according to its bunch length $\tau_\mathrm{FWHM}$ and intensity.
    (a), (d) Number of bunches per bin (color scale saturated at 300); (b), (e) fraction of growing bunches per bin, with the overall fraction in the corner; (c), (f) mean growth rate per bin, with damped and non-oscillating bunches counted as $\operatorname{Im}(\Omega)=0$, and its mean over all bunches in the corner.
    Lines: thresholds from the SD method; their color marks the growth rate on the growth-rate color bar (white marks).}
    \label{fig:MD_pooled_BSM0p05_BLM0p07_pc}
\end{figure*}

To obtain more reliable statistics, we repeated the measurement several times for each voltage ratio.
Figure~\ref{fig:MD_pooled_BSM0p05_BLM0p07_pc} combines all bunches of these measurements for BSM with $r_v=0.05$ and BLM with $r_v=0.07$.
For BSM, the measurements match the predictions very well, both in the general behavior and in the fitted growth rates.
For BLM, the agreement is also good, but more bunches than expected are stable, especially close to the threshold.
In general, cases close to the threshold are poorly reproducible, in particular in BLM.
This is partly due to cycle-to-cycle variations of the beam.
In addition, the onset of an instability is very sensitive to the initial conditions and is therefore inherently random.
Finally, the change of the voltage ratio itself affects the measurement in two ways.
A bunch that becomes unstable already during this process may be saturated when the acquisition starts.
In BLM, the adiabatic phase change from BSM to BLM also induces dipole oscillations as the beam passes through regions of low threshold.
These oscillations affect the growth rate and might change the distribution function.
Despite these limitations, the SD method agrees well with the observed stability behavior in the SPS.
The measurements for all voltage settings are given for completeness in Fig.~\ref{fig:pooled_BSM_BLM_pc} of Appendix~\ref{app:pooled_pc}.

\subsection{Long bunches in BLM}
\begin{figure}[!htb]
    \centering
    \includegraphics[width=\columnwidth]{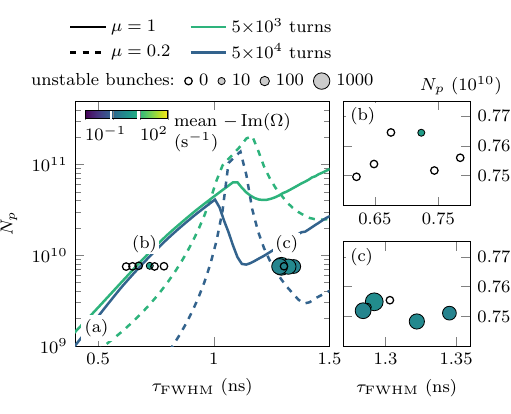}
    \caption{Excitation of instabilities despite a longer bunch length.
    All measurements of 17 April 2026 in BLM with $r_v=0.1$, compared with the intensity thresholds of the HOM at $f_r=914$~MHz from the SD method; line color: instability rise times of $5\times10^3$ and $5\times10^4$ turns, i.e., $-\operatorname{Im}(\Omega)=8.7$ and $0.87$~s$^{-1}$, in the color of that growth rate on the color bar (white marks).
    Each marker is one measurement ($10^4$ turns, on average 3840 bunches), placed at its median intensity and bunch length $\tau_\mathrm{FWHM}$.
    (a) Overview with logarithmic intensity axis; the labels mark the regions enlarged with linear axes in (b), short bunches, and (c), long bunches.}
    \label{fig:Np_th_915_BLM_rv0p1_MD17_summary}
\end{figure}

For longer bunches in BLM with sufficiently high $r_v$, the SD method predicts a drop of the intensity threshold for low $\mu$ due to the non-monotonic $\omega_s$ (Section~\ref{sec:growth_sd}).
To test this, we increased the bunch length by applying phase noise with a higher amplitude for the emittance blow-up.
The strong blow-up, targeting only the bunch center, also changed the distribution function: our fits yielded $\mu=0.2\pm0.1$.
Figure~\ref{fig:Np_th_915_BLM_rv0p1_MD17_summary}(a) confirms that we could increase the bunch length so that the bunches were located in the unstable region.
Without increased emittance blow-up [Fig.~\ref{fig:Np_th_915_BLM_rv0p1_MD17_summary}(b), fitted $\mu$ still around 1], only one of the six measurements showed an instability, with only a small number of bunches involved.
With increased emittance blow-up [Fig.~\ref{fig:Np_th_915_BLM_rv0p1_MD17_summary}(c)], five out of six measurements developed an instability, four of them involving the majority of the bunches.

\section{Conclusions}
\label{sec:conclusions}

In this work, we systematically investigated longitudinal coupled-bunch instability thresholds in single- and double-harmonic rf (SHRF and DHRF) systems with the stability diagram method.
The study combined analytical approximations, a large parameter scan, macroparticle simulations, and beam measurements.
To enable a general comparison independent of a specific narrowband impedance, we revisited the threshold condition for an arbitrary frequency offset between the resonance and the beam harmonics, which provides a conservative intensity threshold.
We further introduced the phase angle of the stability diagram as a characteristic of the beam response.

The inclusion of finite instability growth rates reveals additional characteristics that are not captured in the usual limit $\operatorname{Im}(\Omega)\to0^-$.
In particular, finite growth rates regularize the stability diagrams for a non-monotonic $\omega_s(\mathcal{E})$ and for particle distributions with a singular $d\mathcal{F}/d\mathcal{E}$, for which the marginal threshold can be zero.

For short bunches, the threshold ratio of DHRF and SHRF lies between two analytical limits based on the small-angle approximation (SAA).
When growth-rate effects are negligible compared with the marginal threshold, it approaches the known scaling factor $|1\pm r_v r_h^3|$, with the upper and lower signs corresponding to BSM and BLM, respectively.
In this limit, BSM increases the threshold, whereas BLM initially reduces it to zero at $r_v=1/r_h^3$.
The threshold then recovers and exceeds the SHRF value for $r_v>2/r_h^3$.
For $\Delta\omega_s\ll-\operatorname{Im}(\Omega)\ll2\omega_s(0)$, the threshold ratio instead approaches $\sqrt{1\pm r_v r_h}$.
We derived this factor by extending the known spread-free growth rate in SHRF to DHRF.
Consequently, the relative stability advantage of DHRF can vary substantially with the growth rate.
As the bunch length increases, the SAA generally overestimates the marginal DHRF/SHRF threshold ratio, although exceptions occur for BLM at sufficiently high voltage ratios and tail form factors.

Beyond the short-bunch limit, the systematic parameter scan revealed distinct regimes in which DHRF improves or degrades stability relative to SHRF.
The dipole-dominated regime is separated from the regime dominated by higher azimuthal modes by a transition regime associated with the first maxima of the dipole and quadrupole spectral functions, approximated by Bessel functions of the first and second order.
Within the dipole-dominated regime, the short-bunch subregime is described by the SAA, whereas the remaining subregimes are governed by the local derivative $d\omega_s/d\mathcal{E}$ and the particle distribution.
Stability gains generally arise where $|d\omega_s/d\mathcal{E}|$, rather than the overall synchrotron frequency spread, is larger in DHRF than in SHRF, and vice versa.
For tail form factors $\mu\leq1$, the subregime boundaries approximately coincide with the intersections of $|d\omega_s/d\mathcal{E}|$ of DHRF and SHRF, whereas for $\mu>1$ they shift toward longer bunches as the instability becomes more strongly influenced by particles near the bunch center.

Macroparticle simulations with BLonD reproduced the predicted intensity thresholds and growth rates very well over a broad range of beam and rf parameters.
In addition, the stability diagram method predicts the location of the unstable mode within the synchrotron sideband and in phase space, even for complex cases involving non-monotonic synchrotron frequencies and multiple resonant regions.
Measurements at the CERN SPS further showed good agreement with the predicted stability and growth-rate behavior for both BSM and BLM.
By deliberately varying the rf configuration and bunch parameters, we experimentally observed regions of increased and reduced stability, consistent with the predicted regime-dependent behavior.

The regimes and scaling factors identified here can help decide, already in the design of future synchrotrons, whether a DHRF system is needed to stabilize the beam.
Future work could extend the applicability of the predictions by including the potential-well distortion caused by a broadband impedance as well as by exploring the impact of non-uniform filling and of different distribution functions.

\appendix
\onecolumngrid

\section{Measurements for all voltage settings}
\begin{figure}[!h]
    \centering
    \sbox0{\includegraphics{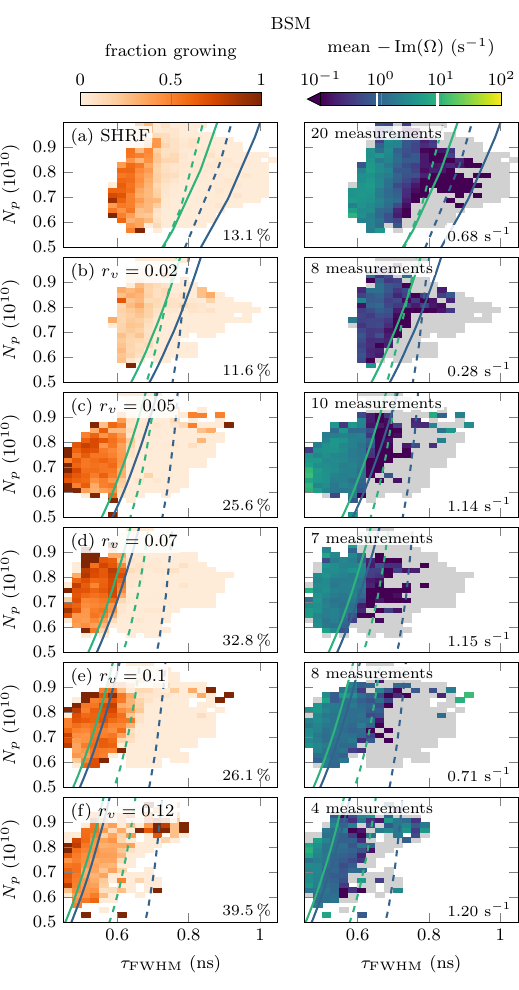}}%
    \sbox2{\includegraphics{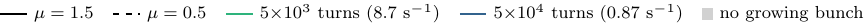}}%
    \includegraphics[width=\dimexpr 0.49\textwidth*\numexpr\wd2\relax/\numexpr\wd0\relax\relax]{figures/pooled_legend_mu0p5_1p5}\\[2pt]
    \includegraphics[width=0.49\textwidth]{figures/pooled_BSM_F1p05ns_postramp_Fpost_pc_no0p03}\hfill
    \includegraphics[width=0.49\textwidth]{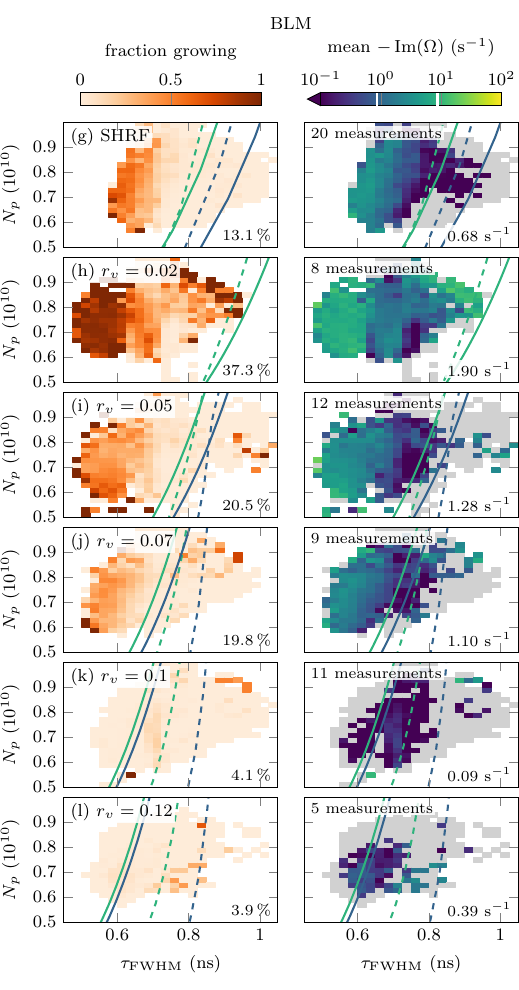}
    \caption{Oscillation behavior of all bunches of all measurements of 17 and 21 April 2026, combined per scheme and voltage ratio: (a) SHRF and (b)--(f) BSM (left), (g) SHRF and (h)--(l) BLM (right), each with $r_v=0.02$, 0.05, 0.07, 0.1, and 0.12.
    Only the bunches in the central 90\% of each batch are included; each bunch is sorted into bins according to its bunch length $\tau_\mathrm{FWHM}$ and intensity.
    In each row, left: fraction of growing bunches per bin, with the overall fraction in the corner; right: mean growth rate per bin, with damped and non-oscillating bunches counted as $\operatorname{Im}(\Omega)=0$, its mean over all bunches in the corner, and the number of measurements.
    Lines: thresholds from the SD method; their color marks the growth rate on the growth-rate color bar (white marks).}
    \label{fig:pooled_BSM_BLM_pc}
\end{figure}

Figure~\ref{fig:pooled_BSM_BLM_pc} summarizes the oscillation behavior of all bunches of all measurements of 17 and 21 April 2026 for every voltage ratio, combined per scheme, together with the thresholds from the SD method.
\label{app:pooled_pc}

\section*{AI Use Disclosure}
We used the AI tool Claude Code (Anthropic) with the language models Claude Fable 5, Claude Fable 5.1, and Claude Opus 5.5.
It wrote Python and LaTeX code for data analysis and for generating figures.
It also helped with the literature search.
We checked the outputs of the code against our results obtained without AI support and against independent calculations.
We verified all information from the literature search in the cited papers themselves.

\twocolumngrid

\bibliography{biblio}

\end{document}